\documentclass{article}

\usepackage[T1]{fontenc}
\usepackage{textgreek}
\usepackage{graphicx}
\usepackage{newunicodechar}
\usepackage{authblk}
\usepackage{setspace}
\usepackage{float}
\usepackage{xcolor}
\usepackage[title]{appendix}
\usepackage{subcaption}
\usepackage[margin=1.25in]{geometry}

\graphicspath{ {./figures/} }

\usepackage{amsmath}

\usepackage{titlesec}
\usepackage{gensymb}
\usepackage{longtable}
\usepackage{tabularx}
\usepackage[utf8]{inputenc}

\usepackage{textcomp}
\usepackage{siunitx}
\usepackage{url}
\usepackage{tikz}
\usepackage{amssymb}
\usepackage{booktabs}
\usetikzlibrary{positioning, arrows.meta, calc, shapes.geometric}
\usepackage{tgheros}

\usepackage[backend=biber,
style=numeric,
sorting=none]{biblatex}
\usepackage[colorlinks=true, linkcolor=blue, citecolor=blue, urlcolor=blue]{hyperref}
\usepackage{cleveref}

\crefname{section}{Sec.}{Secs.}
\crefname{equation}{Eq.}{Eqs.}
\crefname{table}{Tab.}{Tabs.}

\title{Dark Matter estimation as simple as possible}

\author[1*]{Eleonora Panini}
\author[1]{Guido Goldoni}
\author[1]{Eugenio Tufino}
\author[1,2]{Enrico Bertuzzo}

\affil[1]{Department of Physics, Informatics and Mathematics, University of Modena and Reggio Emilia, Italy.}
\affil[2]{INFN sezione di Bologna, via Irnerio 46, 40126 Bologna, Italy}
\affil[*]{Address correspondence to: eleonora.panini@unimore.it}

\date{\today}

\begin{document}
\maketitle

\begin{abstract}
Dark matter reconciles Newtonian physics with cosmological observations on astrophysical scales. Evaluating its contribution in the Universe involves, in principle, a few simple relations, following the early intuitions of  Zwicky and Rubin. Yet, deriving the amount of dark matter and its spatial distribution directly from observational datasets is not straightforward  for the non-specialist, involving data filtering, parameter fitting, model selection, and controlled approximations spread across a vast literature. Here we present and validate a minimal, self-contained framework to extract the fraction and profile of dark matter in large sets of both single galaxies and galaxy clusters, directly from the Spitzer Photometry and Accurate Rotation Curves (SPARC), Southern Abell Redshift Survey (SARS), and Coma datasets. The framework is of quantitative quality and tests favorably with more sophisticated evaluations. It is designed to support instructors and students in introductory courses on astrophysics and cosmology with a limited time allocation.
\end{abstract}

\section{Introduction}

Dark matter (DM) is an unavoidable topic in introductory astrophysics and cosmology curricula. It is both an essential, well-grounded ingredient in contemporary cosmology—accounting for roughly 85\% of the total matter in the Universe—and one of the least understood phenomena at a fundamental level. This tension makes DM an exceptionally rich  subject from a pedagogical point of view. Although the fundamental nature of DM remains a major open question, due to the fact that it may have only gravitational interactions, this same limitation makes observational evidence of DM conceptually accessible through classical mechanics only, at least on astrophysical scales. The velocities of masses in single galaxies and galaxy clusters can be derived using tools readily available to undergraduates, such as Newtonian gravitation, circular orbit dynamics, and the virial theorem. When visible (i.e.~baryonic) mass fails to account for observed orbital velocities, DM is invoked and can be estimated with elementary mathematical tools. 

Beyond its immediate accessibility, introducing DM offers exceptional pedagogical and epistemological value: it scales seamlessly across the undergraduate curriculum while serving as a textbook illustration of how physics constructs and tests explanatory models under uncertainty. By retracing the field's historical trajectory—from Zwicky’s initial application of the virial theorem~\cite{Zwicky1933} and Rubin and Ford’s systematic rotation curve measurements~\cite{Rubin1970} to density profile fitting (e.g., Burkert~\cite{Burkert1995}, Navarro--Frenk--White (NFW)~\cite{Navarro1997}), gravitational lensing~\cite{clowe2006direct}, and Cosmic Microwave Background (CMB) acoustic peaks~\cite{hu2002cosmic,planck2018cosmological}—instructors can revisit the missing mass problem with increasing conceptual and mathematical depth. This progression could enable students to actively deduce evidence from quantitative analysis of real data, rather than relying on authority. Furthermore, they witness the scientific method in action, with convergent, independent evidence gathered across vastly different length scales building confidence in the DM hypothesis, even in the absence of direct detection, while simultaneously reinforcing the universal applicability of gravitational laws.

A typical exercise in introductory courses (see, e.g.~\cite{Carroll_Ostlie_2017}) asks to consider a spiral galaxy with a flat rotation curve, at a constant speed, out to a large radius, and calculate the \textit{total} mass enclosed within that radius required to sustain the given velocity. With the known visible mass within the radius, the DM fraction is readily obtained. A quantitative evaluation of the DM fraction and its distribution in galaxies through hands-on calculations directly from real observational datasets would also be a very pedagogical exercise to conceptualize DM, as highlighted by recent educational initiatives~\cite{villano2023data}. However, a practical implementation presents a number of challenges: freely available datasets are not formatted for pedagogical use, and filtering and several intermediate parameters need to be evaluated through fitting for each cosmological object, which requires numerical literacy and a non-negligible amount of allocated time. Furthermore, extending the DM fraction evaluation to different cosmological length scales and complete sets of objects, to analyze the DM statistical dispersion, requires collecting models and parameters from a vast literature, as well as practical transferable recipes, which are difficult to compile for the non-specialist.

The purpose of this paper is to provide and validate a simple, self-contained, yet quantitative and complete toolbox that overcomes these difficulties, providing all necessary steps, practical recipes, and parameters to make DM evaluation from observational datasets a readily implementable classroom activity even in an introductory course. The framework makes DM estimates possible both in single galaxies and across galaxy clusters, allowing the DM assessment across vastly different length scales. While the scheme is validated with selected results in the literature, obtained using very different methods, it is simple enough to enable  students and instructors to readily estimate the amount of DM over tens of cosmological objects directly from raw data, establishing the DM fraction distribution across the Universe.

The paper is organized as follows. In Sec.~\ref{sec:galaxies} we show how to estimate the DM fraction and profile from a galaxy rotational velocity curve, applying the method to a large set of galaxies. In Sec.~\ref{sec:cluster} we show how to evaluate the total amount of DM in galaxy clusters, and report the evaluated quantities for a set of clusters. A summary and final comments are provided in Sec.~\ref{sec:Conclusions}. To facilitate the implementation, in App.~\ref{app:datasets} we show how to track all necessary information in the SPARC (Spitzer Photometry and Accurate Rotation Curves)~\cite{Lelli2016, sparc} database, Coma cluster~\cite{KaggleComa} and SARS (Southern Abell Redshift Survey) Abell clusters~\cite{Way2005} datasets used in our analysis, while App.~\ref{app:workflow} summarizes the complete step-by-step workflows for reproducing the numerical results.

\section{Spiral galaxies}\label{sec:galaxies}

In typical spiral galaxies, stars organize themselves in a central, almost spherical bulge, surrounded by a thin disk with spiral arms. Additional baryonic matter is present in the form of interstellar gas and dust \cite{BinneyTremaine2008,Weinberg2019Astrophysics}. Stars and gas rotate around an axis passing through the center of the galaxy and perpendicular to the galactic plane, and the corresponding rotational velocities are experimentally measurable via the Doppler effect of emission spectra~\cite{Sofue:2000jx} and made available in public datasets. In this work, we use the SPARC dataset~\cite{Lelli2016, sparc} and a typical example of a rotational velocity curve is shown with dots in Fig.~\ref{fig:rotation_curves}. Since the rotation is completely supported by gravity, spiral galaxies are perfect laboratories to test Newtonian gravity, which precisely governs the solar system, out to galactic scales, typically tens of kpc. 

\subsection{Newtonian formulation}

Our task here is to connect rotational velocities to the galaxy mass. Using the standard Newtonian relation, we can write
\begin{equation}
    \frac{v^2_\text{bar}(R)}{R} = \frac{d\Phi_\text{bar}(R)}{dR},
\end{equation}
where $\Phi_\text{bar}(R)$ is the total baryonic gravitational potential at distance $R$ from the galactic center, measured in the galactic plane. In addition to the total observed velocity, the SPARC dataset provides also the contribution of each baryonic component separately, namely, gas, bulge and disk. These are defined by writing the total gravitational potential as $\Phi_\text{bar}(R) = \sum_k \Phi_k(R)$, where $k \in \left\{\text{gas}, \text{disk}, \text{bulge}\right\}$, and defining, for each component, a corresponding rotational velocity
\begin{equation}\label{eq:v_k}
    \frac{\Upsilon_k\,v_k^2(R)}{R} = \frac{d\Phi_k(R)}{dR},
\end{equation}
where $\Upsilon_k$ is the mass-to-light ratio of the $k^\text{th}$ component, defined through the relation $M_k/L_k \equiv \Upsilon_k M_\odot/L_\odot$, where $M_k$ ($M_\odot$) and $L_k$ ($L_\odot$) are respectively the mass and the luminosity of the $k^\text{th}$ component (Sun) (see Tab.~\ref{tab:constants}). 
\begin{table}[H]
    \centering
    \begin{tabular}{lllc}
        \toprule
        \textbf{Symbol} & \textbf{Value} & \textbf{Description} & \textbf{Reference} \\
        \midrule
        $\rho_{\text{crit}}$ & $1.0 \times 10^{-26} \text{ kg m}^{-3}$ & Critical density of the Universe & \cite{Li2020} \\
        $H_0$ & $73 \text{ km s}^{-1} \text{ Mpc}^{-1}$ & Hubble constant & \cite{Li2020} \\
        $M_\odot$ & $1.9884 \times 10^{30} \text{ kg}$ & Solar mass & \cite{Carroll_Ostlie_2017} \\ 
        $L_\odot$ & $3.828 \times 10^{26} \text{ W}$ & Solar luminosity & \cite{BinneyTremaine2008} \\
        $c$ & $299\,792\,458\,\text{m s}^{-1}$ & Speed of light in vacuum & --- \\
        $G$ & $6.6743 \times 10^{-11}\,\text{m}^3\,\text{kg}^{-1}\,\text{s}^{-2}$ & Newton's gravitational constant & --- \\
        \bottomrule
    \end{tabular}
    \caption{Cosmological and astrophysical constants used in this work.}
    \label{tab:constants}
\end{table}
The velocities $v_k$ at different radii are those actually provided in the dataset, i.e.~SPARC provides velocities as if the mass-to-light ratio of the component were unity. Eq.~\eqref{eq:v_k} follows from the observation that the gravitational potential depends on the mass $M_k$ of the $k^\text{th}$ component, while what experiments actually measure is their luminosity, so that the gravitational potential inferred through the luminosity must be converted into the physical gravitational potential through $\Upsilon_k$. While $\Upsilon_\text{gas} = 1$, $\Upsilon_\text{disk}$ and $\Upsilon_\text{bulge}$ differ from unity, since they depend on the properties of the stars contained in these components (age, composition, etc.). As discussed in Ref.~\cite{McGaugh2016}, we expect $\Upsilon_\text{disk}\sim 0.5$ and $\Upsilon_\text{bulge}\sim 0.7$. 

These considerations prompt us to write the total baryonic velocity as
\begin{equation}\label{eq:baryonic_v_true}
    v_{\text{bar}}^2(R) = v_{\text{gas}}(R)\,|v_{\text{gas}}(R)| + \Upsilon_{\text{disk}}\,v_{\text{disk}}^2(R) + \Upsilon_{\text{bulge}}\,v_{\text{bulge}}^2(R),
\end{equation}
where, as mentioned above, $v_\text{gas}(R)$, $v_\text{disk}(R)$ and $v_\text{bulge}(R)$ are provided in SPARC as a function of the radius from the galactic center (see Tab.~\ref{tab:sparc_galaxy_dataset}). For the gas, we set $\Upsilon_\text{gas}=1$, but we do not take the square of the velocity. This is motivated by the fact that, in the innermost regions of some galaxies, the HI gas distribution exhibits a central depression and the outer gas exerts a stronger outward gravitational pull than the inner gas. In this case, the velocity provided in the dataset is negative~\cite{Lelli2016}, as must be the corresponding contribution to $v_\text{bar}^2(R)$. We take this into account by writing $v_\text{gas}(R) |v_\text{gas}(R)|$. We finally observe that, in some datasets, the bulge measurement is missing due to the limited resolution of the experimental data (see Supplementary Materials (SM), Tab.~\ref{SM-tab:galaxy_params}). In these cases, the dataset simply gives $v_\text{bulge}^2(R)=0$ and the value of $\Upsilon_\text{bulge}$ is irrelevant.

The relation between rotational velocity and the mass that generates the gravitational potential can be made more explicit. At large distances, all the velocities $\sqrt{\Upsilon_k}\,v_k(R)$ of the single components are expected to obey the Keplerian relation~\cite{BinneyTremaine2008,Weinberg2019Astrophysics}
\begin{equation}\label{eq:v_keplerian}
    \sqrt{\Upsilon_k}\, v_k(R) \simeq \sqrt{ \frac{G M_k(R)}{R}},
\end{equation}
where $G$ is Newton's gravitational constant and $M_k(R)$ is the mass of the $k^\text{th}$ component enclosed inside radius $R$. This is precisely the relation obtained for systems with spherical symmetry. Departures from sphericity, due to the disk and possible deformations of the bulge, would appear as possible factors $\mathcal{O}(1)$ in front of the square root. Since they depend on the properties of the disk (which may not be experimentally provided) and do not change appreciably our conclusions, we explicitly neglect them. 

\begin{figure}[H]
    \centering
    \includegraphics[width=0.8\linewidth]{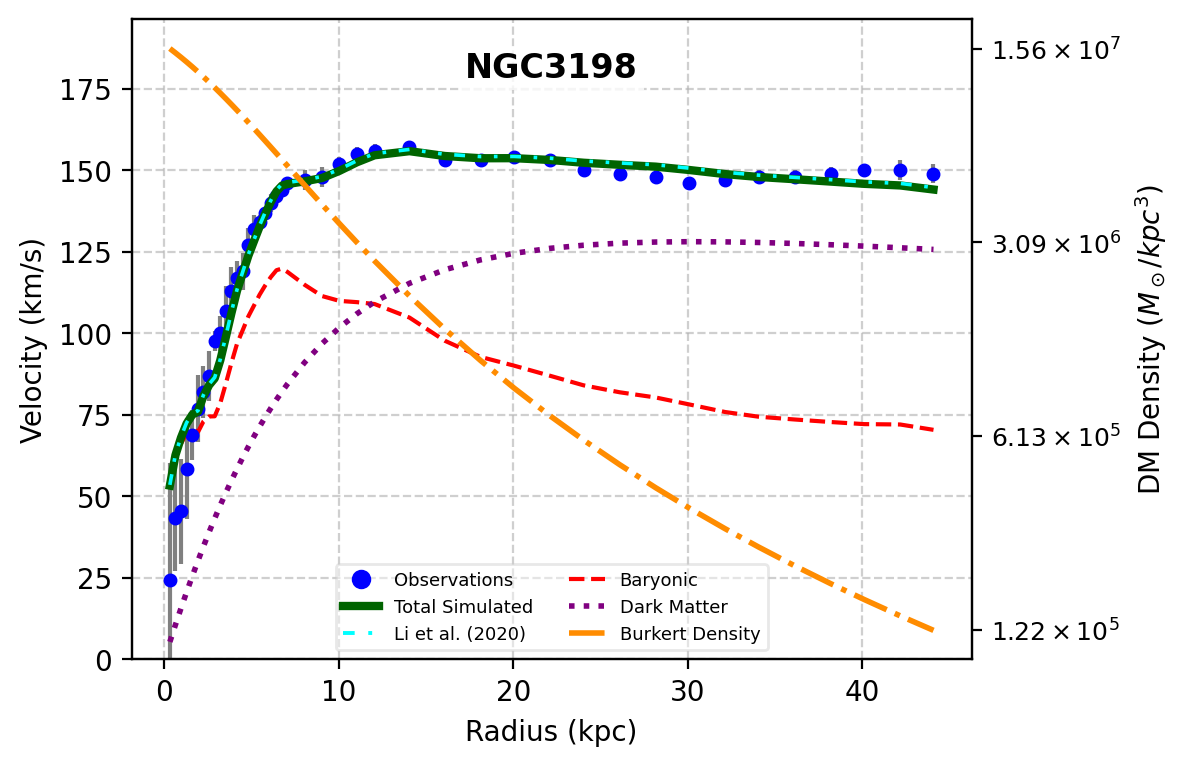}
   \caption{Rotation curve and density profile for the NGC3198 galaxy. Left axis: the blue dots are the experimental data with their observational errors $\sigma_{\text{err}}$~\cite{Lelli2016}; the red dashed line is the baryonic velocity contribution $v_\text{bar}$ [Eq.~\eqref{eq:baryonic_v_true}]; the purple dotted line is the DM velocity contribution $v_\text{DM}(R)$ [Eq.~\eqref{eq:vDM}]; the green solid line is the total simulated velocity $v_\text{tot}(R)$ [Eq.~\eqref{eq:vtot}] and the cyan dash-double-dotted line is the 5-parameter benchmark~\cite{Li2020}. Right axis: the orange dashed-dotted line represents the Burkert density profile $\rho_\text{Bur}$ [Eq.~\eqref{eq:rhoburkert}], with $\rho_s = 1.6 \times 10^7 \, M_\odot/\text{kpc}^3$ and $r_s = 9.4$ kpc, as obtained with the minimization protocol in Sec.~\ref{sec:minimization}, and $\Upsilon_{\text{disk}} = 0.7$ (see also Tab.~\ref{SM-tab:galaxy_params} in SM).}
    \label{fig:rotation_curves}
\end{figure}

The Keplerian prediction $v(R) \sim R^{-1/2}$ at large distances (when all $M_k(R)$ are constant to a good approximation) can be tested against the measured velocity $v_\text{obs}(R)$ of the now very rarefied gas. In  Fig.~\ref{fig:rotation_curves} we show data for galaxy NGC3198 in blue with the corresponding error bars, while the red curve shows the baryonic velocity computed according to Eq.~(\ref{eq:baryonic_v_true}), showing increasing deviation as we move away from the galaxy center: at $R\simeq 7 \,\mbox{kpc}$ (which is the radius inside which most of the baryonic mass is contained), $v_\text{bar}(R)$ starts to decrease as $R^{-1/2}$, while the observed velocity $v_\text{obs}(R)$ tends to flatten. Prediction and observation are clearly in qualitative conflict.

\subsection{DM profile}

The modern interpretation of the discrepancy is that an additional source of gravitational potential is present in the galaxy, increasing the rotational velocity to the observed values. Since this component is invisible to optical instruments, it has been dubbed Dark Matter.\footnote{Conceptually, a second explanation is Modified Newtonian Dynamics (MOND), where Newtonian gravity is not valid on galactic scales. While it may explain galactic rotation curves, it fails to explain other evidence for DM existence. Moreover, all modern incarnations of these theories also introduce some ingredient that behaves as DM~\cite{Cirelli:2024ssz}. Thus, simply introducing DM without modifying gravity is considered the most economic possibility to explain the data.} More precisely, spiral galaxies are embedded in a DM halo, which provides the additional gravitational potential needed to increase the predicted velocity to the observed values.

We follow the literature and describe the spherical halo with the Burkert density profile~\cite{Burkert1995, SalucciBurkert2000}
\begin{equation}\label{eq:rhoburkert}
	\rho_{\text{Bur}}(R) = \frac{\rho_s}{(1 + R/r_s) \left[1 + (R/r_s)^2\right]}\,,
\end{equation}
where the core radius $r_s$ and the central density $\rho_s$ depend on the galaxy. Parameters $\rho_s, r_s$ are to be fixed by best-fitting the rotational curve, as detailed in Sec.~\ref{sec:minimization}. The profile is shown in Fig.~\ref{fig:rotation_curves} for the NGC3198 galaxy.  
Although it is not the only density profile present in the DM literature, it is simple enough for our purposes. Unlike, for example, the NFW profile \cite{Navarro1997}, which may present a cuspy-profile problem~\cite{Li2020}, the Burkert profile features a flat inner core for radii $R \ll r_s$, typically providing good fits to rotation curves of dwarf and spiral galaxies.

Integrating the density in Eq.~\eqref{eq:rhoburkert} we obtain the DM mass inside radius $R$,
\begin{equation}\label{eq:massburkert}
    M_\text{DM}(R) = 2\pi \rho_s\, r_s^3 \left[ \ln\left(1+\frac{R}{r_s}\right) + \frac{1}{2}\ln\left(1+\frac{R^2}{r_s^2}\right) - \arctan\left(\frac{R}{r_s}\right) \right],
\end{equation}
which can be used in Eq.~\eqref{eq:v_keplerian} to determine the DM component of the velocity
\begin{equation}\label{eq:vDM}
    v_\text{DM}(R) = \sqrt{\frac{G\, M_\text{DM}(R)}{R}}.
\end{equation}
The total predicted velocity, including baryonic and DM components, is thus
\begin{equation}\label{eq:vtot}
    v_\text{tot}^2(R) = v_\text{bar}^2(R) + v_\text{DM}^2(R).
\end{equation}

\subsection{Sample selection}

For pedagogical use, care must be taken with the quality of the dataset used. For the SPARC dataset under consideration, we select only galaxies with a high quality flag, $Q=1$~\cite{Lelli2016}. We further exclude galaxies with inclination $i < 30^\circ$ (i.e.~the angle between our line-of-sight, LoS, and the normal to the disk plane), for which signals are weak and errors are expected to be large~\cite{Lelli2016}. Finally, we need to be careful not to incur the disk-halo degeneracy~\cite{vanAlbada1985}. This happens in galaxies in which the observational data do not reach the plateau in the rotational curve. Since the DM and visible distributions are rather similar at small radii, the degeneracy amounts to the observation that for small radii good fits can be obtained either with almost no DM at all or with almost no visible matter at all. In galaxies whose data reach the plateau, the degeneracy is broken because large radii mainly determine the halo parameters $\rho_s$ and $r_s$. In our analysis, we have selected only those galaxies for which the plateau in the rotation curve is clearly reached and there is no disk-halo degeneracy. The full set of selected galaxies is shown in Tab.~\ref{SM-tab:galaxy_params} of the SM. 

\subsection{Fitting parameters}
\label{sec:minimization}

To calculate $v_\text{DM}^2(R)$ we need the DM profile parameters $\rho_s$ and $r_s$, together with $\Upsilon_\text{disk}$ and, possibly, $\Upsilon_\text{bulge}$ if the corresponding velocity is present in the dataset. We start from the standard chi-square function to quantify the mismatch between observed and predicted velocities,
\begin{equation}\label{eq:chi2}
    \chi^2 = \sum_{k=1}^{n} \left( \frac{v_{\text{obs}}(R_k) - v_{\text{tot}}(R_k)}{\sigma_{\text{err}}(R_k)} \right)^2\,,
\end{equation}
where $n$ is the number of data points in the rotation curve and $\sigma_{\text{err}}$ is the measured velocity error provided in the dataset (see Tab.~\ref{tab:sparc_galaxy_dataset}). We follow Ref.~\cite{Li2020} and define the cost function
\begin{equation}\label{eq:chi2_3p}
	\mathcal{J}_{3p}  =  \chi^2 + \left[\frac{1}{0.1} \log_{10}\left(\frac{\Upsilon_\text{disk}}{0.5}\right)\right]^2 + \left[\frac{1}{0.1} \log_{10}\left(\frac{\Upsilon_\text{bulge}}{0.7}\right)\right]^2\,,
\end{equation}
where the additional terms implement log-normal priors on the stellar mass-to-light ratios centered at their fiducial values ($\Upsilon_\text{disk} = 0.5$ and $\Upsilon_\text{bulge} = 0.7$, if present) with a dispersion of $0.1$ dex (decimal exponent).

Before detailing the fitting procedure and results, we summarize the more accurate fitting method used in Ref.~\cite{Li2020}, which we use as a benchmark to validate our numerical framework. In Ref.~\cite{Li2020} the DM halo profile is parameterized using the virial velocity, $V_{200}$, and the halo concentration, $C_{200}$, which are defined as $V_{200} = 10 \,C_{200} \,r_s \,H_0$ and $C_{200} = R_{200}/r_s$, respectively, where $R_{200}$ is the virial radius, i.e.~the distance at which the average halo density is $200$ times the critical density of the Universe, $\rho_{\text{crit}}$, and $H_0$ is the Hubble constant (see Tab.~\ref{tab:constants}). In addition to the free parameters $V_{200}$, $C_{200}$, $\Upsilon_\text{disk}$ (and possibly $\Upsilon_\text{bulge}$),  the set of fitting parameters includes the galaxy distance from Earth, $D$, and the disk inclination $i$. Note that a nominal value for these parameters, $D_\text{tab}$ and $i_\text{tab}$, is given in the SPARC dataset (see Tab.~\ref{tab:sparc_galaxy_dataset}). When $D$ and $i$ are updated in the fit, the radii $R_k$ given in the dataset and the velocities $v_\text{obs}(R)$ and $v_\text{bar}(R)$ must be appropriately rescaled. This can be understood as follows:
\begin{itemize}
    \item The distance $D$ enters into the determination of the radius $R$ from the galactic center, since this is computed in terms of the angle $\theta$ between the galactic center and the object of interest as $R = D\,\theta$. Therefore, when $D \neq D_\text{tab}$, all radii $R_k$ in the dataset must be rescaled to $\left.R_k\right|_D =(D/D_\text{tab})  \left.R_k\right|_{D_\text{tab}}$. 
    \item The distance $D$ also enters the computation of the luminosity $L$ in terms of the apparent flux $F$ through $L = 4\pi D^2\,F$, hence in the baryonic mass, which, as discussed above, satisfies $M_\text{bar} \propto L$. Using $R \propto D$ and $M_\text{bar} \propto D^2$ in Eq.~\eqref{eq:v_keplerian} yields $v_{\text{bar}} \propto \sqrt{D}$, so that $\left.v_{\text{bar}}\right|_D =\sqrt{D / D_{\text{tab}}}\left. v_{\text{bar}}\right|_{D_\text{tab}} $. 
    \item The inclination $i$ connects the LoS velocity measured by telescopes via the Doppler effect and the physical rotational velocity $v_\text{obs}$ via $v_{\text{LoS}} = v_{\text{obs}} \sin i$. Changing the inclination keeping $v_\text{LoS}$ fixed means that $\left.v_\text{obs}\right|_i = (\sin i_\text{tab}/\sin i) \left.v_\text{obs}\right|_{i_\text{tab}}$. Accordingly, the corresponding observational velocity uncertainties rescale by the same factor, $\left.\sigma_{\text{err}}\right|_{i} = (\sin i_{\text{tab}} / \sin i)\,\left.\sigma_{\text{err}}\right|_{i_{\text{tab}}}$.
\end{itemize} 

Considering the 5(6)-parameter fit, the overall cost function in Ref.~\cite{Li2020} is evaluated by extending the cost function \eqref{eq:chi2_3p} to include Gaussian priors for these geometrical parameters:
\begin{equation}\label{eq:chi2_3p_5p}
	\mathcal{J}_{5p} = \mathcal{J}_{3p} + \left( \frac{D - D_{\text{tab}}}{\sigma_D} \right)^2 + \left( \frac{i - i_{\text{tab}}}{\sigma_i} \right)^2,
\end{equation}
where $\sigma_D$ and $\sigma_i$ are the errors on $D_\text{tab}$ and $i_\text{tab}$, respectively, provided by the SPARC catalog (see Tab.~\ref{tab:sparc_galaxy_dataset}). Note that, in Eq.~\eqref{eq:chi2_3p_5p}, $\mathcal{J}_{3p}$ is formally the same as defined in Eq.~\eqref{eq:chi2_3p}, but evaluated using the re-scaled velocities and radii.

The minimization of the non-linear multi-parameter $\mathcal{J}_{5p}$ function is not trivial, due to multiple quasi-degenerate minima, favoring entrapment in possibly unphysical regions, which is normally dealt with using stochastic methods. In Ref.~\cite{Li2020} minimization is obtained using a Markov Chain Monte Carlo (MCMC) approach. Implementing the same procedure (we use the \texttt{emcee} python library \cite{foremanmackey2019,foremanmackey2013}), including the ranges for the $V_{200}$ and $C_{200}$ parameters reported in~\cite{Li2020} ($V_{200} \in [10, 500] \text{ km s}^{-1}$ and $C_{200} \in [0.1, 1000]$), we reproduce their 5(6)-parameter best-fit results within $1\%$ for all but one galaxy, NGC2903, for which we find a different $C_{200}$.

The procedure in \cite{Li2020} has several drawbacks from the pedagogical point of view. First, while statistically robust, the original full 5(6)-parameter MCMC sampling is computationally demanding and may require numerical literacy, which might not be available in an undergraduate setting. Second, $\rho_s, r_s$ have a direct physical meaning that the fitting parameters $V_{200}, C_{200}$ do not have, while the parameters $D, i$, while quantitatively relevant, are concerned with  experimental details which are not directly related to the DM description; in a didactic activity related to the DM physics, it would be desirable to avoid dealing with them. Therefore, we validate  a simpler computational scheme, as detailed below.

First, we checked that one can directly use $\rho_s$ and $r_s$ as fitting parameters, despite the non-linear map between the two sets. The performance of the algorithm deteriorates only for 4 galaxies, when passing from the uniform scan over $(V_{200}, C_{200})$ to the non-linear scan over $(\rho_s, r_s)$. 
Next, we minimize $\mathcal{J}_{3p}$ [Eq.~\eqref{eq:chi2_3p}] keeping only the $\rho_s$, $r_s$, $\Upsilon_\text{disk}$ ($\Upsilon_\text{bulge}$) parameters, i.e. fixing $D$ and $i$, with respect to the MCMC procedure used above. This is justified because the $D$ and $i$ parameters obtained in the MCMC fit are typically close to their nominal, tabulated values. 

Finally, we use a different, more efficient optimization algorithm, namely Differential Evolution (DE) (\texttt{scipy.optimize} Python library) \cite{storn1997differential, virtanen2020scipy}, which is a global stochastic method. The algorithm iteratively evolves a population of candidate solutions (90 or 120 agents for 3 or 4 parameters, respectively) by an evolutionary method, through mutations, crossover (rate 0.5), and selection, retaining the new agent only if it strictly minimizes the cost function, until the population variance converges below a tolerance threshold ($10^{-8}$). We tested alternative deterministic optimizers, which often remain trapped in local minima, and MCMC itself, which is robust, but computationally slow. The DE algorithm with only 3(4) fitting parameters provides a good compromise between evaluation time and accuracy, finding a minimum of $\mathcal{J}_{3p}$ [Eq.~\eqref{eq:chi2_3p}] within $0.01\%$ of the MCMC result, and is thus easily accessible to students.

Once the best-fit parameters $(\rho_s, r_s, \Upsilon_\text{disk}, [\Upsilon_\text{bulge}])$ are obtained for each galaxy, we evaluate the mass budget at the outermost observed radius $R_\text{max}$ probed by the dataset. Using Eqs.~\eqref{eq:baryonic_v_true} and~\eqref{eq:v_keplerian}, the enclosed baryonic mass is
\begin{equation}\label{eq:mbar_gal}
    M_\text{bar}(R_\text{max}) = \frac{R_\text{max}\, v_\text{bar}^2(R_\text{max})}{G}\,,
\end{equation}
while the enclosed DM mass $M_\text{DM}(R_\text{max})$ follows directly from Eq.~\eqref{eq:massburkert}. The total galactic mass is therefore defined as
\begin{equation}\label{eq:mtot_dmfrac_gal}
    M_\text{tot} = M_\text{bar}(R_\text{max}) + M_\text{DM}(R_\text{max}).
\end{equation}

\begin{figure}[H]
    \centering
    \includegraphics[width=0.7\linewidth]{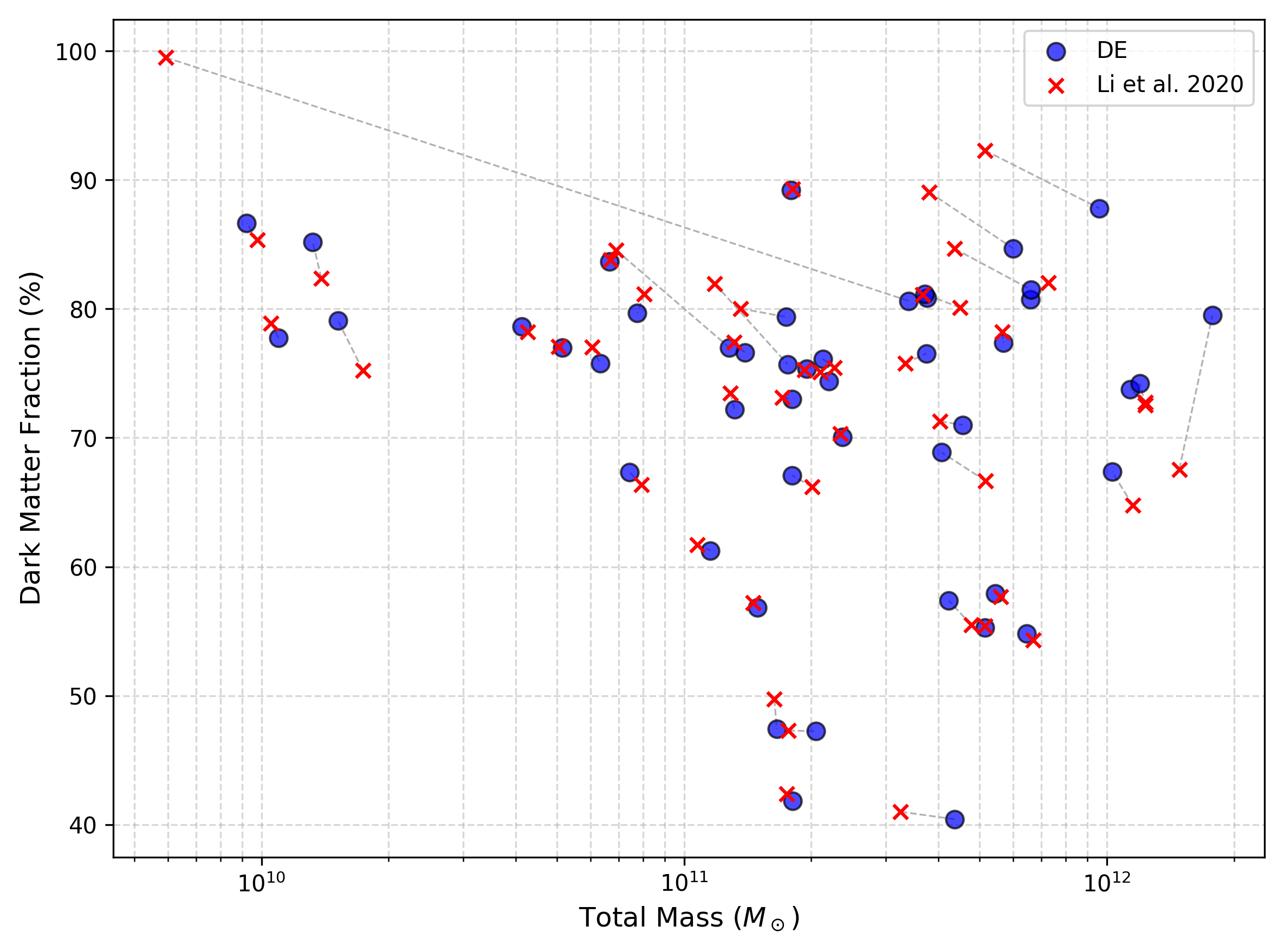}
   \caption{DM fraction $\%M_\text{DM}$ versus total mass $M_\text{tot}$ for the SPARC dataset sample. Blue dots: results obtained via the 3(4)-parameter DE optimization. Red crosses: results obtained via a 5(6)-parameter MCMC sampling~\cite{Li2020}. Dotted lines connect the two estimates for the same target galaxy.}
    \label{fig:DM_fraction}
\end{figure}

\subsection{Validation}
\label{sec:validation}

The numerical evaluation outlined in the previous sections is simple enough to be implemented in an introductory course with little effort. In this section we want to show that, despite its simplicity, the approach retains a quantitative quality. 

In Fig.~\ref{fig:DM_fraction} we compare the estimated DM fraction ($\%M_\text{DM} = 100 \times M_\text{DM}(R_\text{max})/M_\text{tot}$) vs the total galactic mass, computed using our simplified 3(4)-parameter algorithm (blue dots), with the benchmark~\cite{Li2020}. For most galaxies we obtain an agreement within a few percent. For some galaxies, the discrepancy is in the $10\text{--}20\%$ ballpark, and only for one galaxy (IC4202) is the difference greater (see the red cross in the upper left part of the plot).

The quality of our simplified approach can also be evaluated by an overall comparison with the observed rotational curves. For NGC3198, we show in Fig.~\ref{fig:rotation_curves} our calculated $v_\text{tot}$ (green curve). On this scale, our results are essentially indistinguishable from the calculations in~\cite{Li2020} and clearly reproduce the observational curve, contrary to the visible contribution (red dashed line). Note that the DM contribution (purple dotted line) is the most relevant at large distances from the galactic center, as expected. For completeness, in Fig.~\ref{fig:rotation_curves} we also show the Burkert density profile. 

In Fig.~\ref{SM-fig:galaxy_grid} of the SM we report the full set of rotational velocity distributions for the selected galaxies, compared with the predicted curves described in this section. The quality of the fit to the observational rotation curves can also be quantitatively evaluated from Eq.~\eqref{eq:chi2} divided by the degrees of freedom $n-p$~\cite{Taylor1997,HughesHase2010,Bevington2003}, $\chi^2_\text{red} = \chi^2/(n - p)$, where $n$ is the number of data points in the rotation curve and $p = 3$ ($4$) is the number of free parameters for galaxies without (with) a bulge component. The complete set of converged fit parameters and $\chi^2_{\text{red}}$ values is given in SM Tab.~\ref{SM-tab:galaxy_params}. For the majority of the galaxies (36 out of 47), $\chi^2_\text{red}$ falls within the range $0.1$ to $2.9$, confirming that our simplified method reproduces the observed rotation curves well. A smaller subset of 11 galaxies exhibits higher values (between $3.7$ and $8.5$, reaching $11.4$ for NGC2403).

\begin{figure}[H]
	\centering
	\includegraphics[width=0.7\textwidth]{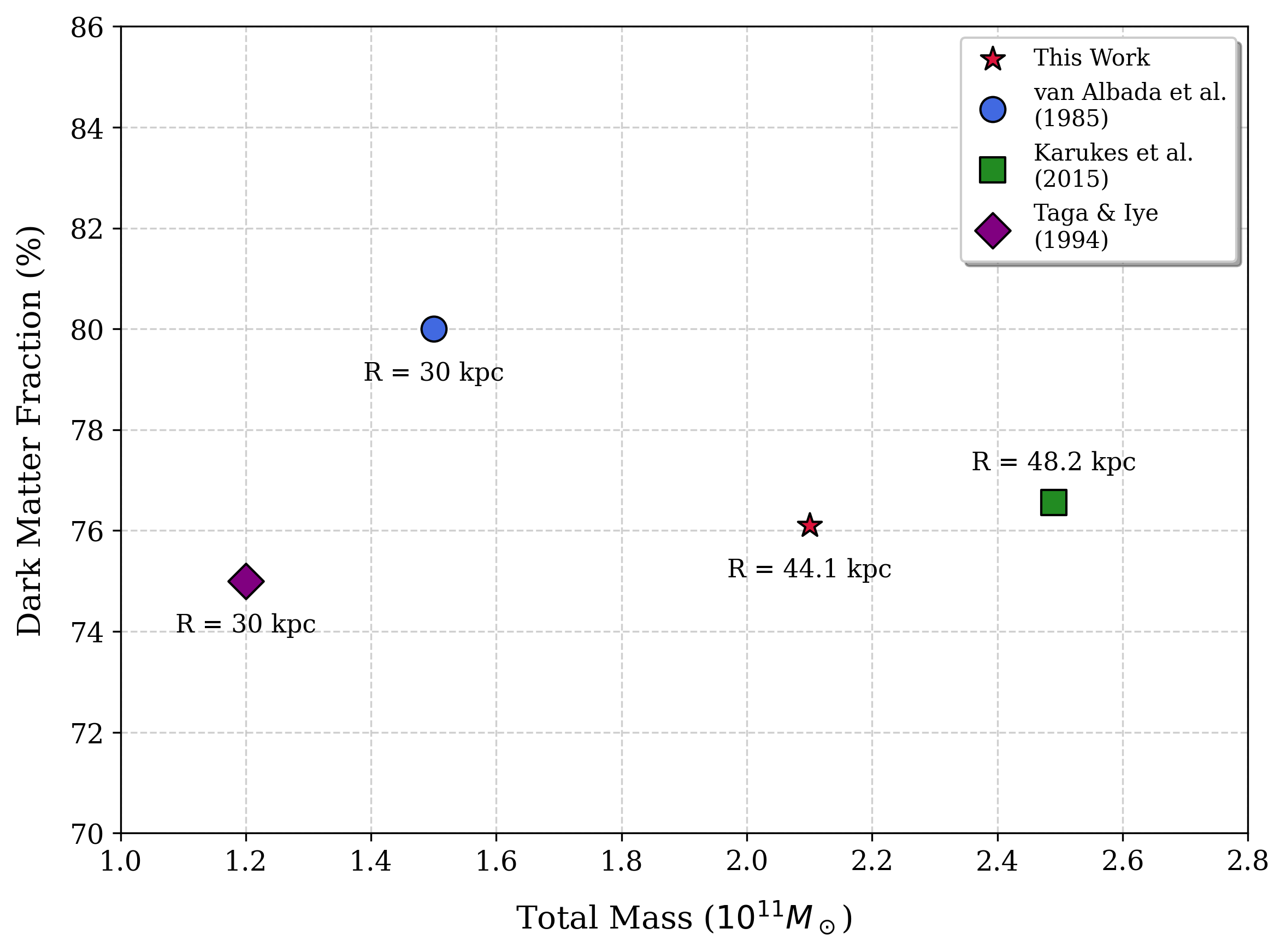}
	\caption{Comparison of the DM fraction $\%M_\text{DM}$ versus total galaxy mass $M_\text{tot}$ for NGC3198. Red star: our approach. Blue circle: van Albada et al.~\cite{vanAlbada1985}. Green square: Karukes et al.~\cite{Karukes2015}. Purple diamond: Taga \& Iye~\cite{Taga1994}. Labels indicate the maximum radius probed by the datasets in each study.}
	\label{fig:ngc3198_dm}
\end{figure}

Finally, in Fig.~\ref{fig:ngc3198_dm} we compare our estimates for the dark and total masses of NGC3198, as derived from rotational velocity data, with those obtained using alternative methodologies~\cite{vanAlbada1985,Karukes2015,Taga1994}. For Ref.~\cite{Karukes2015}, which only reports the best-fit halo parameters and virial mass, we evaluate the enclosed mass at the outermost observed radius ($R = 48.2\,\text{kpc}$) via Eq.~\eqref{eq:massburkert}, adding their stellar disk mass and the helium-corrected HI mass ($1.33\,M_\text{HI}$~\cite{Lelli2016}) from Ref.~\cite{Gentile2013}. Our results are in good agreement with all three studies, yielding a consistent DM fraction ($75\%\text{--}80\%$) and an enclosed total mass increasing with the probed radius.

\section{Cluster dynamics}\label{sec:cluster}

As seen in the previous section, the DM hypothesis reconciles Newtonian gravity with observations at the galactic scale. Studying the dynamics of galaxy clusters extends the validity of the gravitational law to physical scales of order $1\text{--}10$ Mpc.

Clusters are gravitationally bound structures whose visible components consist of heated gas and $\mathcal{O}(10^2\text{--}10^3)$ galaxies. As in the case of spiral galaxies, objects inside the cluster move with a velocity determined by the total gravitational potential and are thus sensitive to the presence of both DM and luminous matter. Unlike what happens in spiral galaxies, however, the motion is not simply a rotation around the cluster's center, so that the estimation of the individual contributions of matter is more involved. Unlike stars in a galaxy, therefore, a meaningful representation of velocities of galaxies in a cluster is the velocity distribution. 

To compare predictions with observational data, in this section we use the Coma \cite{KaggleComa} and SARS datasets \cite{Way2005}. An example of a velocity distribution within a cluster is shown in Fig.~\ref{fig:gauss}.

\subsection{The virial theorem approach}
\label{sec:virial}

The key for a quantitative analysis is the use of the virial theorem~\cite{goldstein2002classical}, which for a bound system and in the cluster center of mass frame reads
\begin{equation}
    2 \langle K \rangle + \langle U \rangle = 0,
\end{equation}
where $\langle K\rangle$ and $\langle U \rangle$ are the average kinetic and gravitational potential energies, respectively. The virial approach was already advocated by F. Zwicky in the pioneering works that studied DM in the context of Coma cluster dynamics~\cite{Zwicky1933,Zwicky1937}. The idea is relatively simple: both $\langle K \rangle$ and $\langle U\rangle$ can be written in terms of a virial mass $M$, the typical radius $R$ of a sphere that contains the mass $M$ and an average squared velocity $\langle v^2 \rangle$, as~\cite{Ryden2017}
\begin{equation}
    \langle K \rangle = \frac{1}{2} M \langle v^2 \rangle, \qquad \langle U \rangle \simeq - \frac{G\, M^2}{R}.
\end{equation}
The second equation is only approximately true because $\mathcal{O}(1)$ factors depending on the exact definitions of $M$ and $R$ may appear. Since these do not qualitatively affect our arguments, and have only a limited impact on the quantitative conclusions, we always drop them. Given that $\langle U \rangle$ is the total gravitational potential energy, it is clear that $M$ is a proxy for the total mass producing a gravitational potential, i.e. the sum of visible and dark contributions, while $R$ represents the total radius of the cluster. 

There is an intrinsic ambiguity in these definitions, as a cluster does not have a well-defined physical boundary $R$~\cite{Bryan1998}. A commonly adopted prescription is to define a \textit{virialized} cluster as a sphere that has an average density corresponding to $200 \rho_\text{crit}$~\cite{Duffy2008}. Hence, taking $M = M_{200}$ and $R = R_{200}$, we can write 
\begin{equation}\label{eq:M200}
    M_{200} = \frac{4\pi}{3} \,200 \rho_\text{crit} \,R_{200}^3.
\end{equation}
The reference value for the mean density is motivated by theoretical analysis of cluster formation using the spherical collapse model, showing that the final density of a virialized cluster is close to $200 \rho_\text{crit}$ \cite{Bryan1998, Mo2010}. From now on, we adopt this definition. 

Applying the virial theorem, we conclude that
\begin{equation}\label{eq:virial}
    M_{200} \simeq \frac{ \langle v^2 \rangle \, R_{200}}{G}.
\end{equation}
Once $\langle v^2 \rangle$ is known (see Sec.~\ref{sec:velocity_dispersion}), $M_{200}$ and $R_{200}$ can be computed solving Eqs.~(\ref{eq:M200}) and (\ref{eq:virial}) at the same time.

\subsection{Data filtering and velocity dispersion}
\label{sec:velocity_dispersion}

The mean squared velocity $\langle v^2 \rangle$ is obtained from two cluster datasets, Coma~\cite{KaggleComa} (see Tab.~\ref{tab:sdss_coma_dataset}) and SARS Abell clusters~\cite{Way2005} (see Tab.~\ref{tab:sars_abell_dataset}). To determine $\langle v^2 \rangle$ we need the LoS velocity. This is explicitly given only in the SARS dataset (Tab.~\ref{tab:sars_abell_dataset}), but since the Coma dataset (Tab.~\ref{tab:sdss_coma_dataset}) provides the $k^\text{th}$-galaxy's redshift, $z_k$, the corresponding LoS velocity can be simply computed using 
\begin{equation}\label{eq:vlos}
    v_{\text{LoS},k} \simeq c\, z_k \,,
\end{equation}
where $c$ is the speed of light (see Tab.~\ref{tab:constants}), since we only consider clusters that are relatively close to us, for which $z_k \ll 1$~\cite{Ryden2017}. 

For a given cluster in the dataset, not all galaxies present in the data actually belong to the cluster. The raw data, indeed, present LoS measurements that may contain galaxies that happen to be placed either between Earth and the cluster, or beyond the cluster itself. To remove these spurious entries from the dataset, a filtering procedure must be applied. First, we select galaxies with radial velocity inside a $\pm 6000\,\text{km s}^{-1}$ window around the peak velocity to eliminate galaxies that are very far away from the cluster; second, we refine our filtering procedure following the Median Absolute Deviation (MAD) technique~\cite{1990AJ....100...32B}, which consists in (i) computing the median $\tilde{v}$ of the velocities of the galaxies selected in the previous step; (ii) computing $\text{MAD} = \text{median}(|v_{\text{LoS},k} - \tilde{v}|)$ and (iii) eliminating all galaxies for which $|v_{\text{LoS},k} - \tilde{v}| > 3\sigma_{\text{MAD}}$, where $\sigma_\text{MAD} = \text{MAD}/0.6745$. This process is iterated until the sample is stable and no more galaxies are eliminated. In Tab.~\ref{SM-tab:clusters_mass_budget2} of the SM we report, for each cluster, the initial number of galaxies in the dataset and the number of retained galaxies after filtering.
 
Per se, the information about the LoS velocity just gives us one component of the full velocity vector. However, in sufficiently old clusters we expect isotropy to hold to a reasonable degree of approximation, hence 
 
\begin{equation}\label{eq:<v2>}
    \langle v^2 \rangle \simeq 3\, \sigma_\text{LoS}^2, \qquad \sigma_\text{LoS}^2 = \left\langle ( v_\text{LoS} - \langle v_\text{LoS} \rangle )^2 \right\rangle,
\end{equation}
with $\sigma_\text{LoS}$ the LoS velocity dispersion and $\langle \cdot \rangle$ denoting the average over the $N$ galaxies retained in the filtered cluster sample. 
After the filter is applied, we can compute $\langle v^2 \rangle$ (hence, $M_{200}$ and $R_{200}$) and proceed with the mass computation described below. Failing to apply an appropriate filter would badly overestimate $M_{200}$ and $R_{200}$. This can be understood from Eqs.~\eqref{eq:M200} and~\eqref{eq:virial} which, after solving the system, give $R_{200} \propto \sigma_\text{LoS}$ and $M_{200} \propto \sigma_\text{LoS}^3$.

\subsection{Mass computation}
\label{sec:mass_computation}

We begin from the visible component, consisting of stars and intra-cluster gas. To determine the stellar mass of the cluster galaxies, we must convert the apparent magnitudes given in the datasets (see Tabs.~\ref{tab:sdss_coma_dataset} and \ref{tab:sars_abell_dataset}) into physical luminosities, evaluating the absolute magnitudes, $\mathcal{M}_k$, from the distance modulus $\mu$ and applying a suitable mass-to-light ratio ($\Upsilon$)~\cite{BinneyTremaine2008}. The procedure slightly differs between the Coma and SARS datasets due to the different observables, extinction corrections, and photometric bands provided in the two surveys~\cite{KaggleComa,Way2005}.

\begin{itemize}

\item \textbf{Coma dataset:} The Coma dataset provides redshift values between  $0.0124$ and $0.0494$ \cite{KaggleComa}, so for a nearby cluster ($z_k \ll 1$), the luminosity distance can be approximated by the linear Hubble law $D_L \simeq c \, z_{\text{cluster}}/H_0$, where the cluster's bulk redshift $z_{\text{cluster}}$ is computed as the median of the individual galaxies' redshifts.

The absolute magnitude $\mathcal{M}_{r,k}$ of the galaxy in the $r$-band is obtained by correcting the apparent magnitude $m_{r,k}$ for the galactic dust extinction coefficient $A_{r,k}$ (both included in the dataset, see Tab.~\ref{tab:sdss_coma_dataset}) and the distance modulus $\mu = 5 \log_{10}\left[D_{L}/(10\,\text{pc})\right]$,
\begin{equation}\label{eq:Mr_coma}
    \mathcal{M}_{r,k} = m_{r,k} - A_{r,k} - \mu.
\end{equation}
The solar absolute magnitude in the $r$-band is taken as $\mathcal{M}_{\odot,r} = 4.67$ \cite{Bell2003, Willmer2018}. The intrinsic luminosity $L_{r,k}$ and the corresponding stellar mass $M_{\text{star},k}$ are thus
\begin{equation}\label{eq:mass_coma}
    L_{r,k} = 10^{-0.4 (\mathcal{M}_{r,k} - \mathcal{M}_{\odot,r})} \,L_\odot, \qquad M_{\text{star},k} = \Upsilon_r \, \frac{M_\odot}{L_\odot}L_{r,k}.
\end{equation}
We take a typical mass-to-light ratio $\Upsilon_r \simeq 2.0$ for the older stellar populations dominating the Coma cluster~\cite{Bell2003}. The total stellar mass of the cluster is finally obtained by summing over its $N$ galaxies, $M_{\text{star}} = \sum_{k=1}^N M_{\text{star},k}$.

\item \textbf{SARS dataset:} The SARS dataset provides Abell clusters with redshift between $0.0$ and $0.31$ \cite{Way2005}. Here the LoS velocity $v_{\text{LoS},k}$ is provided directly in $\text{km s}^{-1}$. We therefore compute the redshift as $z_k = v_{\text{LoS},k}/c$ and $z_{\text{cluster}}$ as for the Coma dataset.

In this dataset, the apparent magnitude $m_{B,k}$ in the $B$-band already includes the correction for galactic extinction $A_{B,k}$~\cite{Way2005}. Therefore, the absolute magnitude is computed simply as
\begin{equation}\label{eq:Mb_abell}
    \mathcal{M}_{B,k} = m_{B,k} - \mu,
\end{equation}
with $\mu$ calculated using the derived $z_{\text{cluster}}$ exactly as we did for the Coma cluster. 

Using the solar absolute magnitude in the $B$-band ($\mathcal{M}_{\odot,B} = 5.48$~\cite{BinneyTremaine2008, Willmer2018}), the $B$-band luminosity and the individual stellar mass are calculated as
\begin{equation}\label{eq:mass_abell}
    L_{B,k} = 10^{-0.4 (\mathcal{M}_{B,k} - \mathcal{M}_{\odot,B})}\,L_\odot, \qquad M_{\text{star},k} = \Upsilon_B\,\frac{M_\odot}{L_\odot} L_{B,k},
\end{equation}
where we adopt $\Upsilon_B \simeq 5.0$, consistent with standard stellar population synthesis models for $B$-band observations~\cite{Bell2003,hogg1999}. Again, the total stellar mass is $M_{\text{star}} = \sum_{k=1}^N M_{\text{star},k}$.
\end{itemize}
The estimation of the gas mass is more involved, since it would in principle require data coming from studies of X-ray emission profiles. While these are available for some clusters, the information must be searched for separately and is not provided in the dataset we are considering. 
A simple estimate of this contribution has, however, been provided in Ref.~\cite{Giodini2009} as
\begin{equation}\label{eq:mgas_def}
    M_\text{gas} \simeq 6.51\times 10^{-2} \, M_{200} \left(\frac{M_{200}}{2.86\times 10^{14} \, M_\odot}\right)^{0.21}. 
\end{equation}
This estimate has been validated using clusters with masses ranging from $10^{13} M_\odot$ to $10^{15} M_\odot$. In order to use it, we further restrict the considered clusters to have masses in the range $10^{13} M_\odot \leq M_{200} \leq 5 \times 10^{15} M_\odot$.

Once the total stellar and gas masses are known, the total baryonic mass of the cluster is $M_\text{bar} = M_\text{star} + M_\text{gas}$. Using $M_\text{bar}$ in Eq.~\eqref{eq:virial} instead of $M_{200}$—with $R_{200}$ known from the simultaneous solution of Eqs.~\eqref{eq:M200} and~\eqref{eq:virial}—and applying the isotropy relation~\eqref{eq:<v2>}, the LoS velocity dispersion expected from visible matter alone is
\begin{equation}\label{eq:sigma_bar}
    \sigma_\text{bar} = \sqrt{\frac{G\, M_\text{bar}}{3\, R_{200}}}\,.
\end{equation}
The estimated $\sigma_\text{bar}$ is found to be well below the observed dispersion $\sigma_\text{LoS}$, signaling that the gravitational potential generated by visible matter alone is not sufficient to explain the data, and DM must be invoked. The DM mass is thus computed as
\begin{equation}\label{eq:method_1}
    M_\text{DM} = M_{200} - M_\text{bar} = M_{200} - M_\text{star} - M_\text{gas}.
\end{equation}
By construction, $M_\text{DM}$ is defined so that the simulated LoS velocity dispersion dictated by the total mass,
\begin{equation}\label{eq:sigma_sim}
    \sigma_\text{sim} = \sqrt{\frac{G\, M_{200}}{3\, R_{200}}}\,,
\end{equation}
coincides with the observed value $\sigma_\text{LoS}$ in Eq.~\eqref{eq:<v2>}.

\begin{figure}[thb]
    \centering
    \includegraphics[width=0.55\linewidth]{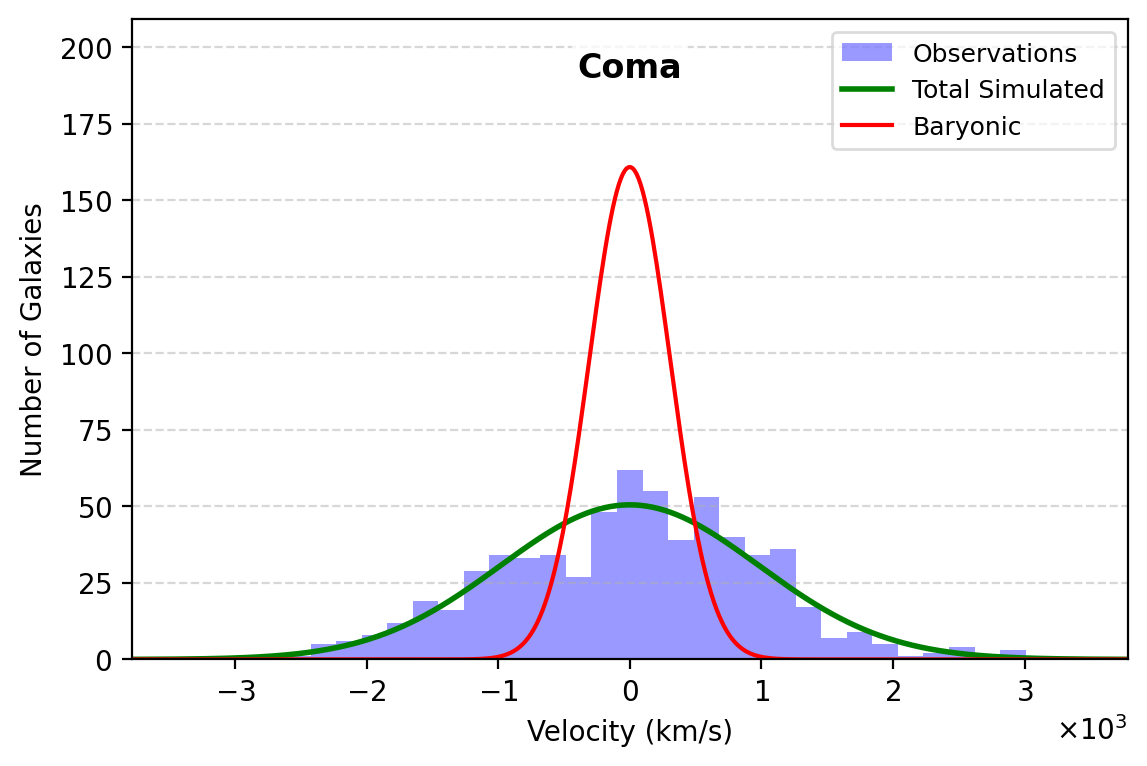}
    \caption{Velocity distribution for the Coma cluster~\cite{KaggleComa} in its rest frame. The blue filled bars represent the observed galaxy counts $O_{k}$ binned by rest-frame LoS velocity $v_{\text{LoS}} - \langle v_{\text{LoS}} \rangle$. Red curve: expected Gaussian distribution with width $\sigma_\text{bar}$ if only baryonic mass were present. Green curve: estimated Gaussian distribution with width $\sigma_\text{sim}$ including the dominant DM component (both curves are scaled to match the binned counts). For Coma we obtain $M_\text{DM}/M_{200}=90.15\%$, $M_\text{gas}/M_{200}=9.31\%$, $M_\text{star}/M_{200}=0.55\%$, $M_{200} = 1.57\times 10^{15} M_\odot$, as defined in Eq.~\eqref{eq:M200}. See also Tab.~\ref{SM-tab:clusters_mass_budget2} and Fig.~\ref{SM-fig:cluster_grid2} in SM.}
    \label{fig:gauss}
\end{figure}
In Fig.~\ref{fig:gauss} we show the velocity distribution of the galaxy population for the case of the Coma cluster. The theoretical curves are unit-normalized Gaussian distributions centered at zero in the cluster rest frame, scaled by the number of retained member galaxies $N$ and the histogram bin width so that they directly match the binned galaxy counts. The red Gaussian curve (with width $\sigma_\text{bar}$) shows the velocity distribution corresponding to the visible matter in the cluster, which clearly does not fit well the data. Adding DM (green curve, with width $\sigma_\text{sim}$), the Gaussian velocity distribution fits quite well the experimental data. We emphasize that, contrary to the case of single galaxies in Sec.~\ref{sec:galaxies}, there is no fitting procedure here: a single set of relations and parameters reproduces a large selection of clusters with good agreement, as shown in detail in SM Fig.~\ref{SM-fig:cluster_grid2}.

\begin{figure}[H]
    \centering
    \includegraphics[width=0.55\linewidth]{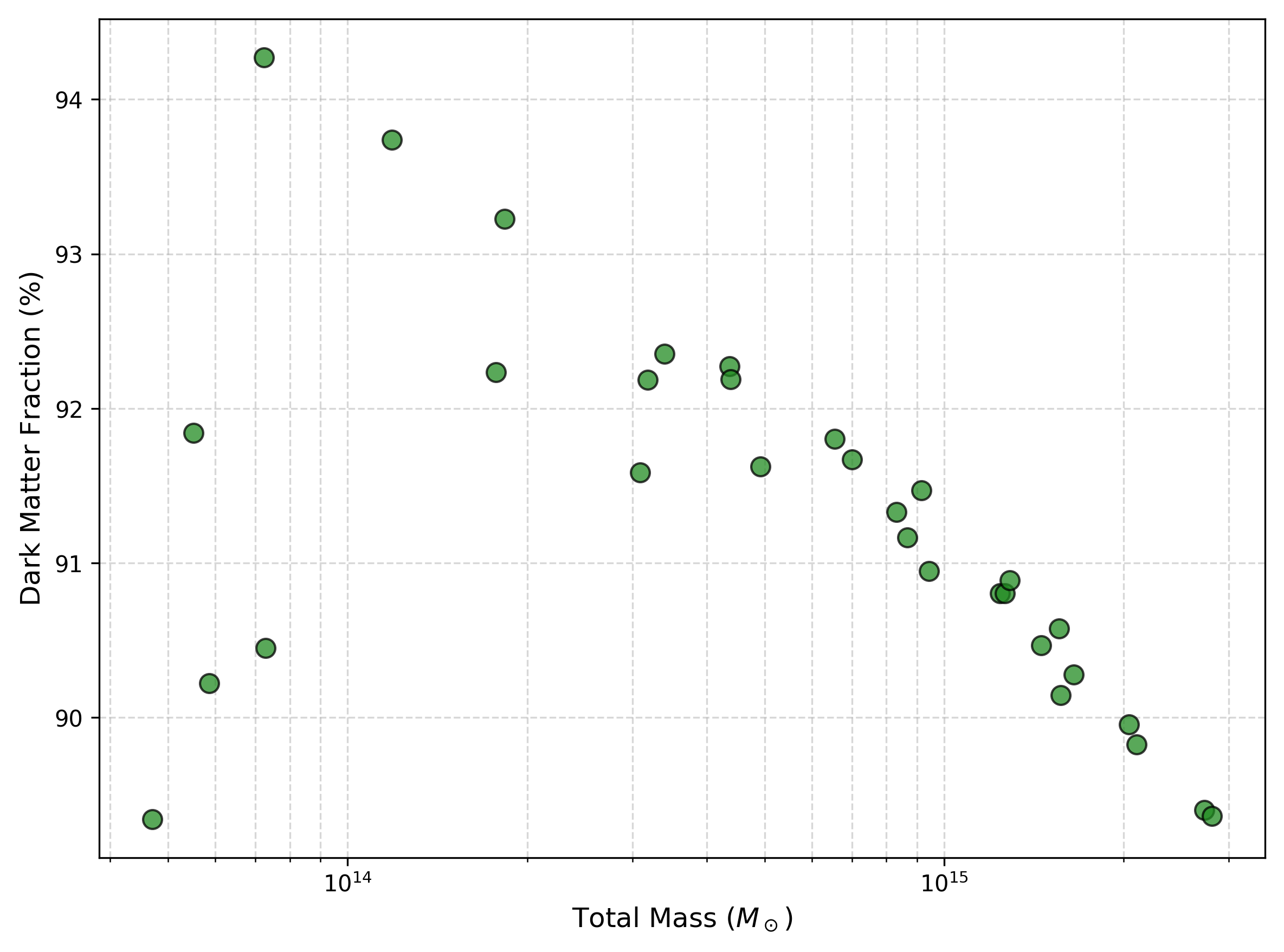}
    \caption{DM fraction $\%M_\text{DM}$ versus total cluster mass $M_{200}$ for the SARS sample and Coma dataset.}
    \label{fig:DM_vs_Mtot_cluster}
\end{figure}

In Fig.~\ref{fig:DM_vs_Mtot_cluster} we report the DM fraction as a function of the total cluster mass obtained using our method, for the selected SARS clusters sample and Coma cluster (see  Fig.~\ref{SM-fig:cluster_grid2} in SM, related parameters are in Tab.~\ref{SM-tab:clusters_mass_budget2}). There is a clear trend: for cluster masses below $10^{14} M_\odot$, the DM fraction exhibits wider scatter in the $(89\text{--}94)\%$ range; above $\sim 10^{14} M_\odot$, it peaks around $93\text{--}94\%$ and then steadily decreases as we move to larger masses. This behavior is consistent with the literature. For masses smaller than about $10^{14} M_\odot$, the gas and stellar fractions are comparable~\cite{Gonzalez:2013awy}. As $M_{200}$ increases, the star fraction quickly decreases while the gas fraction increases, becoming the dominant baryonic component around $10^{14} M_\odot$. This is due to the fact that more massive clusters have deeper gravitational potentials and are able to retain more gas, which instead tends to be dispersed in the shallower potentials of smaller clusters due to the action of Active Galactic Nuclei and supernov\ae. Thus, for masses above $10^{14} M_\odot$, the dominant components are gas and DM. Since, according to Eq.~(\ref{eq:mgas_def}), $M_\text{gas}$ increases as $M_{200}^{1.21}$ and thus faster than $M_{200}$, the total fraction of DM is a decreasing function of the total cluster mass, which is precisely what is observed in Fig.~\ref{fig:DM_vs_Mtot_cluster}. 

\subsection{Validation}

The DM evaluation outlined in Secs.~\ref{sec:virial}--\ref{sec:mass_computation} is straightforward and an overview at a glance of the quality of the prediction of the velocity distribution can be obtained from Fig.~\ref{SM-fig:cluster_grid2} in the SM. The quality of the agreement between the theoretical Gaussian velocity distribution and the observational dataset can be quantitatively evaluated via the reduced binned Pearson's Chi-Square~\cite{Pearson1900, Taylor1997}. To perform this comparison, let $O_k$ be the observed galaxy counts with rest-frame velocities $v_{\text{LoS}} - \langle v_{\text{LoS}} \rangle$ falling in the $k^\text{th}$ bin, and $E_k$ the expected counts computed by integrating the theoretical Gaussian distribution, normalized to the number $N$ of observed galaxies, centered at zero and with standard deviation $\sigma_{\text{sim}}$,
\begin{equation}\label{eq:Ek_cluster}
E_k = N \int_{v_k}^{v_{k+1}} \frac{1}{\sqrt{2\pi}\,\sigma_{\text{sim}}} e^{-v^2/(2\sigma_{\text{sim}}^2)}\,dv,    
\end{equation}
where $v = v_{\text{LoS}} - \langle v_{\text{LoS}} \rangle$ is the rest-frame LoS velocity and $[v_k, v_{k+1}]$ are the edges of the $k^\text{th}$ bin. 
The $\chi^2_{\nu}$ is then calculated over $b$ bins\footnote{The velocity domain is initially discretized into 39 bins. To preserve the validity of the chi-squared approximation in the sparse Gaussian tails without discarding any observed member galaxies, adjacent bins with expected counts below unity are iteratively combined into $b$ super-bins until every bin satisfies $E_k \ge 1$~\cite{Cochran1952, Cochran1954, Agresti2013, HughesHase2010}.} as
\begin{equation}
\label{eq:chisq_cluster2}
    \chi_\nu^{2}=\frac{1}{b-p}\sum_{k=1}^{b}\frac{(O_{k}-E_{k})^{2}}{E_{k}} \,,
\end{equation}
where $p=3$ represents the degrees of freedom constrained by the data: the mean velocity (zero in the cluster rest frame), the total velocity dispersion $\sigma_{\text{sim}}$, and the sample size $N$ fixed to match the observed number of galaxies~\cite{Taylor1997, Hou2009}. The resulting $\chi^2_{\nu}$ values (reported in SM Tab.~\ref{SM-tab:clusters_mass_budget2}) across all clusters in our sample fall within a range between $0.38$ and $1.95$, indicating an overall good agreement between the observed velocity distributions and the theoretical Gaussian curves.

\begin{figure}[H]
    \centering
    \begin{subfigure}[b]{0.48\linewidth}
        \centering
        \includegraphics[width=\linewidth]{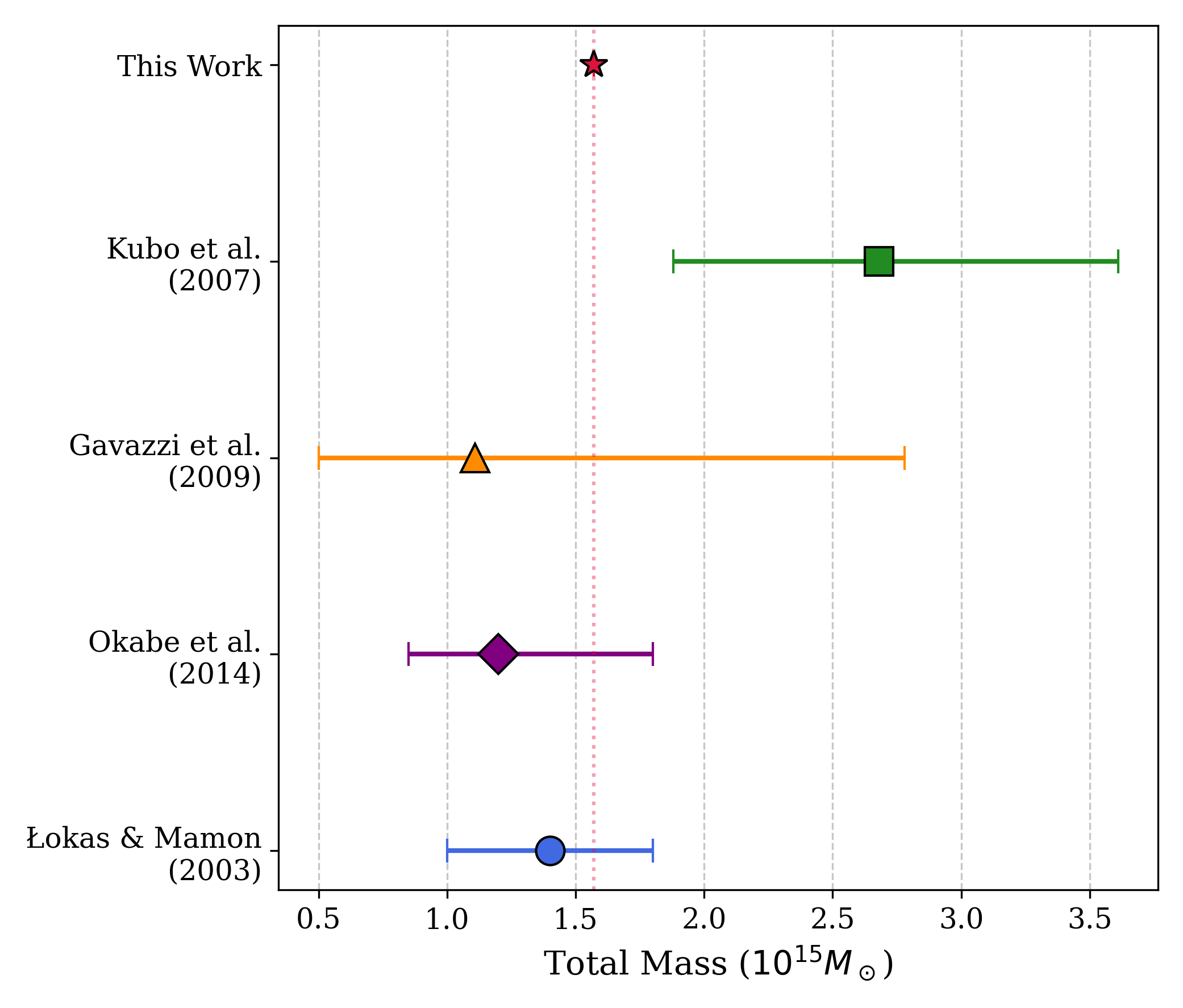}
        \caption{}
        \label{fig:coma_mass} 
    \end{subfigure}
    \hfill
    \begin{subfigure}[b]{0.48\linewidth}
        \centering
        \includegraphics[width=\linewidth]{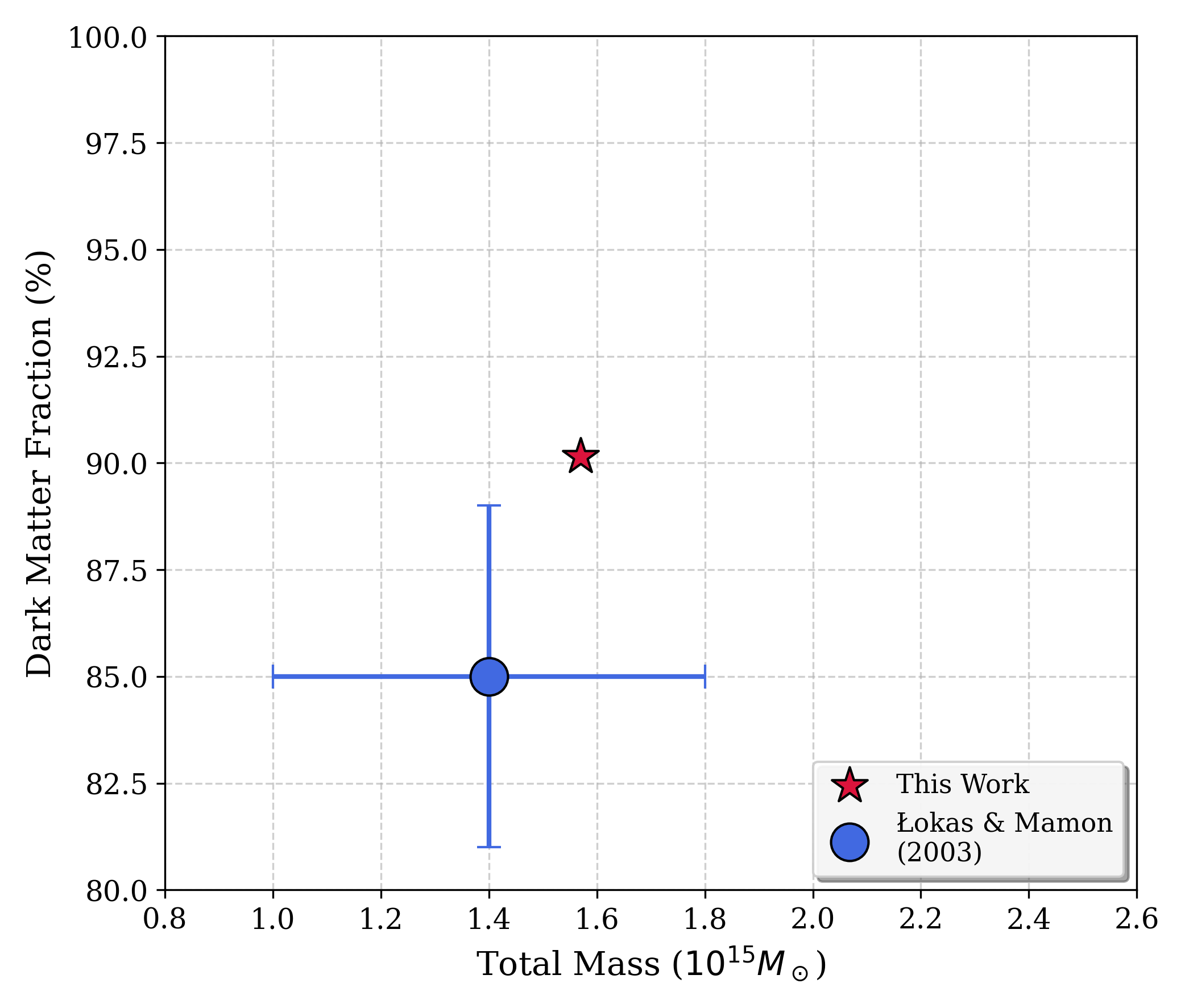}
        \caption{}
        \label{fig:coma_dm}
    \end{subfigure}
   \caption{Coma cluster mass budget comparison. \textbf{(a)} Left panel: total mass comparison $M_{200}$. Our result (red star) is compared against other literature estimates: Kubo et al.~\cite{Kubo2007} (green square), Gavazzi et al.~\cite{Gavazzi2009} (orange triangle), Okabe et al.~\cite{Okabe2014} (purple diamond), and \L{}okas \& Mamon~\cite{LokasMamon2003} (blue circle). \textbf{(b)} Right panel: DM fraction $\%M_\text{DM}$ versus total mass $M_{200}$. Our estimate (red star) is compared with the kinematic derivation from \L{}okas \& Mamon~\cite{LokasMamon2003} (blue circle).}
    \label{fig:cluster_comparison_literature}
\end{figure}
Comparison with the literature validates the above method. For the Coma cluster, we show in Fig.~\ref{fig:coma_mass} our estimate compared to estimates by Kubo et al.~\cite{Kubo2007}, Gavazzi et al.~\cite{Gavazzi2009}, Okabe et al.~\cite{Okabe2014}, and \L{}okas and Mamon~\cite{LokasMamon2003}, obtained with different methods. Our prediction falls well within the $1\sigma$ error bars of Gavazzi et al., Okabe et al., and \L{}okas and Mamon, and lies just below the lower $1\sigma$ bound of Kubo et al. In Fig.~\ref{fig:coma_dm} we show our prediction for the DM fraction versus the total cluster mass compared with that obtained in~\cite{LokasMamon2003} (the DM fraction could not be extracted from the other references). The good agreement shows that our simplified analysis correctly captures the bulk of cluster physics.

\section{Conclusions}\label{sec:Conclusions}

The goal of the proposed framework is to provide instructors with an out-of-the-box method which allows students to perform hands-on evaluation of the DM fraction and distribution in the Universe, directly from publicly available observational datasets, both for single galaxies and for galaxy clusters. The approach is designed for raw SPARC, Coma and SARS datasets and it is accessible in an introductory course in astrophysics and cosmology, since it only requires familiarity with Newtonian gravity, the virial theorem, and numerical minimization, competencies which are available, or easy to provide, in undergraduate studies in physics. We do not aim here at simulating the DM distribution for one or a few selected galaxies with the highest possible confidence; rather, we provide a transferable protocol which can be applied to a large number of spiral galaxies and galaxy clusters with available observational datasets, so that students may feel that adopted solutions are not \textit{ad hoc} for specific cases. In a pedagogical path on DM, this could allow students to directly check not only the typical amounts of DM in single galaxies or clusters, but also its statistical distribution.

The approach connects and simplifies several established strategies, so that calculations can be repeated with very little effort from scratch and without additional information within a limited time allocation. Calculations can be easily reproduced without relying on prepared data and procedures geared to students; to facilitate the implementation, a concise outline of the method is reported in App.~\ref{app:workflow}, for galaxies and clusters separately. However, it is the instructor's choice whether the whole framework, or parts of it, should be reproduced from scratch in the course, depending on the specific educational context and goals, and the available time. For this purpose, we also provide, in the SM, tables of ready-to-use parameters, from which the DM distribution can be estimated for a large set of cosmological objects with analytical formulas only. We also provide simplified datasets and commented Python notebooks to reproduce our results in the classroom which can be freely downloaded from a public GitHub repository~\cite{CosmoEduLabRepo}.\footnote{A version of DM calculations adapted to secondary school students is also implemented in a digital platform under construction (see \href{https://cosmo-edu-lab.unimore.it}{cosmo-edu-lab.unimore.it}).} 

The simplicity of the framework does not substantially reduce the quality of the approach. We systematically compare the results of the proposed framework with more accurate computations and estimates obtained by a variety of methods, confirming that quantitative estimates of DM can be extracted for a large set of galaxies and galaxy clusters. For a large subset of the employed databases, we have demonstrated a favorable comparison with more sophisticated calculations and with observations, and qualitative agreement with DM fraction estimates from other techniques. Therefore, our approach can also be used for quick estimates in professional use.

\section*{Acknowledgments} 
This work was partially supported by University of Modena and Reggio Emilia -- Fondazione di Modena, Project \textit{"From dark matter to a bright school: an interdisciplinary educational pathway through cosmology"} funded by Fondo di Ateneo per la ricerca Anno 2025. The work of EB is partly supported by
the Italian INFN program on Theoretical Astroparticle Physics (TAsP). We thank G. Sghedoni for critical reading of the manuscript and useful discussions. Google Gemini was used to assist with the development, review, formatting, and documentation of the accompanying Python scripts and notebooks, as well as manuscript editing. The authors reviewed all AI-assisted material and take full responsibility for the reported results.

\section*{Code and Data availability}

Python notebooks to reproduce the plots are available at \href{https://github.com/cosmo-edu-lab/cosmo-edu-lab/tree/main/App/notebooks}{https://github.com/cosmo-edu-lab/cosmo-edu-lab/tree/main/App/notebooks}. The datasets can be downloaded from the references in the bibliography. 
In the above \href{https://github.com/cosmo-edu-lab/cosmo-edu-lab/tree/main/App/notebooks}{GitHub repository}, together with the analysis notebooks \href{https://github.com/cosmo-edu-lab/cosmo-edu-lab/blob/main/App/notebooks/Clusters.ipynb}{\texttt{Clusters.ipynb}} and \href{https://github.com/cosmo-edu-lab/cosmo-edu-lab/blob/main/App/notebooks/Galaxies.ipynb}{\texttt{Galaxies.ipynb}}, we provide the pre-formatted datasets split individually for each galaxy and cluster. Specifically, the individual galaxy rotation curves are stored in the \href{https://github.com/cosmo-edu-lab/cosmo-edu-lab/tree/main/App/notebooks/datasets/Rotmod_LTG}{\texttt{Rotmod\_LTG}} folder (e.g., \href{https://github.com/cosmo-edu-lab/cosmo-edu-lab/blob/main/App/notebooks/datasets/Rotmod_LTG/NGC2903_rotmod.dat}{\texttt{NGC2903\_rotmod.dat}}), while the SARS cluster datasets are located in the \href{https://github.com/cosmo-edu-lab/cosmo-edu-lab/tree/main/App/notebooks/datasets/cluster_data_tot}{\texttt{cluster\_data\_tot}} folder (e.g., \href{https://github.com/cosmo-edu-lab/cosmo-edu-lab/blob/main/App/notebooks/datasets/cluster_data_tot/Abell0080.txt}{\texttt{Abell0080.txt}}). The Coma cluster dataset and the auxiliary galaxy table with distance and inclination are stored as two separate files, \href{https://github.com/cosmo-edu-lab/cosmo-edu-lab/blob/main/App/notebooks/datasets/Abell1656(Coma).csv}{\texttt{Abell1656(Coma).csv}} and \href{https://github.com/cosmo-edu-lab/cosmo-edu-lab/blob/main/App/notebooks/datasets/Table.txt}{\texttt{Table.txt}}, respectively. Finally, the file containing our resulting 3(4)-parameter DE fit parameters is available in \href{https://github.com/cosmo-edu-lab/cosmo-edu-lab/blob/main/App/notebooks/datasets/DE_3p.csv}{\texttt{DE\_3p.csv}}, alongside the 5(6)-parameter Burkert MCMC benchmark catalog from Ref.~\cite{Li2020} in \href{https://github.com/cosmo-edu-lab/cosmo-edu-lab/blob/main/App/notebooks/datasets/parameter_Burkert.txt}{\texttt{parameter\_Burkert.txt}}. Step-by-step instructions for downloading the datasets, configuring the input paths, and executing the notebooks either locally or on Google Colab are provided in the \href{https://github.com/cosmo-edu-lab/cosmo-edu-lab/blob/main/App/notebooks/README.md}{\texttt{README.md}} file.

\begin{appendices}
\setcounter{table}{0}
\renewcommand{\thetable}{\thesection.\arabic{table}}
\setcounter{figure}{0}
\renewcommand{\thefigure}{\thesection.\arabic{figure}}
\renewcommand{\theHtable}{A.\arabic{table}}  \renewcommand{\theHfigure}{A.\arabic{figure}}
\section{Datasets overview}
\label{app:datasets}

To make the implementation easier, we summarize in Tab.~\ref{tab:sparc_galaxy_dataset} the data provided in the SPARC dataset~\cite{Lelli2016, sparc} used in this paper. To each symbol used in  Sec.~\ref{sec:galaxies}, we associate the name of the corresponding variable, as found in the original data files, the units in which the data are provided, and a brief description. Data present in the dataset and not relevant to our analysis have not been reported. At the top of the table we also add a link that points to the relevant file in which the data is contained.

\begin{table}[H]
    \centering
    {\small \setlength{\tabcolsep}{10pt}
    \textbf{\href{https://astroweb.case.edu/SPARC/SPARC_Lelli2016c.mrt}{Table 1: Galaxy Sample}} \\[0.4em]
    \begin{tabular}{l l l p{6.5cm}}
    \toprule
    \textbf{Symbol} & \textbf{Name in the file} & \textbf{Unit} & \textbf{Description} \\
    \midrule
    $D_\text{tab}$ & \texttt{D} & Mpc & Galactic distance from Earth \\
    $\sigma_D$ & \texttt{e\_D} & Mpc & Uncertainty on $D$ \\
    $i_\text{tab}$ & \texttt{Inc} & deg & Galactic inclination \\
    $\sigma_i$ & \texttt{e\_Inc} & deg & Uncertainty on $i$ \\
    $Q$ & \texttt{Q} & --- & Quality flag \\
    \bottomrule
    \end{tabular}
    
    \vspace{0.5cm}
    
    \textbf{\href{https://astroweb.case.edu/SPARC/MassModels_Lelli2016c.mrt}{Table 2: Mass Models}} \\[0.4em]
    \begin{tabular}{l l l p{6.5cm}}
    \toprule
    \textbf{Symbol} & \textbf{Name in the file} & \textbf{Unit} & \textbf{Description} \\
    \midrule
    $R_k$ & \texttt{Rad} & kpc & Distance from the galactic center \\
    $v_\text{obs}(R_k)$ & \texttt{Vobs} & km/s & Measured rotational velocity \\
    $\sigma_\text{err}(R_k)$ & \texttt{errV} & km/s & Measured uncertainty on $v_\text{obs}(R_k)$\\
    $v_\text{gas}(R_k)$ & \texttt{Vgas} &  km/s & Velocity due to the HI/He gas \\
    $v_\text{disk}(R_k)$ & \texttt{Vdisk} &  km/s & Velocity due to the stellar disk \\
    $v_\text{bulge}(R_k)$ & \texttt{Vbul} &  km/s & Velocity due to the central bulge \\

    \bottomrule
    \end{tabular}
    }
       \caption{Overview of the variables extracted from the SPARC dataset~\cite{Lelli2016, sparc} used for the galactic DM evaluation reported in Sec.~\ref{sec:galaxies}. The full dataset can be downloaded from this website:  \protect\url{https://astroweb.case.edu/SPARC/}\protect\footnotemark.}
    \label{tab:sparc_galaxy_dataset}
\end{table}
\footnotetext{In the SPARC homepage click \texttt{Table1.mrt} and \texttt{Table2.mrt} to download.}
We also summarize in Tabs.~\ref{tab:sdss_coma_dataset} and~\ref{tab:sars_abell_dataset} the data provided in the Coma~\cite{KaggleComa} and SARS~\cite{Way2005} datasets, respectively, that have been used for the analysis presented in Sec.~\ref{sec:cluster}, with the corresponding link. 
While Coma is a unique cluster, experimental data for the SARS dataset are provided cluster by cluster, so that a cluster identifier is needed, in addition to the one for the galaxies contained in such cluster.

\begin{table}[H]
    \centering
    {\small \setlength{\tabcolsep}{10pt}
    \textbf{\href{https://www.kaggle.com/datasets/mertalkan98/coma-cluster}{COMADAT: Coma cluster dataset}} \\[0.4em]
    \begin{tabular}{l l l p{6.5cm}}
    \toprule
    \textbf{Symbol} & \textbf{Name in the file} & \textbf{Unit} & \textbf{Description} \\
    \midrule
    $k$ & \texttt{objid} & --- & Galaxy identifier \\
 
    $m_{r,k}$ & \texttt{modelmag\_r} &  mag & Apparent magnitude ($r$-band) \\
    $A_{r,k}$ & \texttt{extinction\_r} & mag & LoS galactic extinction parameter ($r$-band)\\
    $z_k$ & \texttt{redshift} & --- & Galaxy's redshift \\
    \bottomrule
    \end{tabular}}
    \caption{Parameters provided in the Coma cluster (Abell 1656) dataset~\cite{KaggleComa} that have been used in the computations of Sec.~\ref{sec:cluster}. The full dataset can be downloaded from this website:  \protect\url{https://www.kaggle.com/datasets/mertalkan98/coma-cluster}.}
    \label{tab:sdss_coma_dataset}
\end{table}

\begin{table}[H]
    \centering
    {\small \setlength{\tabcolsep}{10pt}
    \textbf{\href{http://vizier.nao.ac.jp/viz-bin/VizieR?-source=J/AJ/130/2012}{table2: Velocity data}} \\[0.4em]
    \begin{tabular}{l l l p{6.5cm}}
    \toprule
    \textbf{Symbol} & \textbf{Name in the file} & \textbf{Unit} & \textbf{Description} \\
    \midrule
    --- & \texttt{Cluster} & --- & Cluster identifier \\
    $k$ & \texttt{ID} & --- & Galaxy identifier in the considered cluster \\

    $v_{\text{LoS},k}$ & \texttt{RV} &  km/s & Measured LoS velocity \\
    $m_{B,k}$ & \texttt{bmag} &  mag & Apparent magnitude ($B$-band) \\
    \bottomrule
    \end{tabular}}
   \caption{Experimental data extracted from the SARS dataset~\cite{Way2005} used in the computations of Sec.~\ref{sec:cluster}. The full dataset can be downloaded from the following websites:  \protect\url{http://vizier.nao.ac.jp/viz-bin/VizieR?-source=J/AJ/130/2012}\protect\footnotemark; \protect\url{https://ned.ipac.caltech.edu/uri/NED::InRefcode/2005AJ....130.2012W}.}
    \label{tab:sars_abell_dataset}
\end{table}
\footnotetext{In the \texttt{Preferences} box on the left, select \texttt{max: unlimited} and \texttt{HTML table}, then click the \texttt{Submit} button.}

\section{Analysis workflow}
\label{app:workflow}

To facilitate the reproduction of our results—either from scratch or by following the accompanying Python notebooks~\cite{CosmoEduLabRepo}—we summarize below the complete step-by-step workflows for spiral galaxies (Sec.~\ref{sec:galaxies}) and galaxy clusters (Sec.~\ref{sec:cluster}).

\subsection{Spiral galaxies}

\noindent\textbf{Step 1 -- Sample selection}
\begin{itemize}
    \item From the SPARC database (Tab.~\ref{tab:sparc_galaxy_dataset}), select galaxies with quality flag $Q = 1$, nominal inclination $i_\text{tab} \ge 30^\circ$, and rotation curves extending clearly into the outer flat plateau to avoid the disk--halo degeneracy (Sec.~\ref{sec:galaxies}).
    \item For each galaxy, extract the radii $R_k$, observed velocities $v_\text{obs}(R_k)$, observational uncertainties $\sigma_\text{err}(R_k)$, and baryonic velocity components $v_\text{gas}(R_k)$, $v_\text{disk}(R_k)$, and $v_\text{bulge}(R_k)$.
\end{itemize}

\noindent\textbf{Step 2 -- Baryonic and DM velocity model}
\begin{itemize}
    \item Compute the squared baryonic velocity $v_\text{bar}^2(R)$ via Eq.~\eqref{eq:baryonic_v_true} (setting $v_\text{bulge}(R) = 0$ if no bulge is present).
    \item Describe the spherical DM halo with the Burkert density profile $\rho_\text{Bur}(R)$ [Eq.~\eqref{eq:rhoburkert}].
    \item Evaluate the enclosed DM mass $M_\text{DM}(R)$ [Eq.~\eqref{eq:massburkert}] and the DM velocity contribution $v_\text{DM}(R)$ [Eq.~\eqref{eq:vDM}].
    \item Combine the two components into the total predicted rotational velocity $v_\text{tot}(R) = \sqrt{v_\text{bar}^2(R) + v_\text{DM}^2(R)}$ [Eq.~\eqref{eq:vtot}].
\end{itemize}

\noindent\textbf{Step 3 -- Parameter optimization}
\begin{itemize}
    \item Keep distance and inclination fixed at their tabulated values ($D_\text{tab}$ and $i_\text{tab}$).
    \item Determine the $p = 3$ free parameters $(\rho_s, r_s, \Upsilon_\text{disk})$—or $p = 4$, including $\Upsilon_\text{bulge}$, when $v_\text{bulge} \neq 0$—by minimizing the cost function $\mathcal{J}_{3p}$ [Eq.~\eqref{eq:chi2_3p}], which combines the standard $\chi^2$ [Eq.~\eqref{eq:chi2}] with $0.1\,\text{dex}$ log-normal priors centered at $\Upsilon_\text{disk} = 0.5$ and $\Upsilon_\text{bulge} = 0.7$.
    \item Perform the global minimization using Differential Evolution with a population of $90$ ($120$) agents for $3$ ($4$) parameters, crossover rate $0.5$, and convergence tolerance $10^{-8}$ (Sec.~\ref{sec:minimization}).
\end{itemize}

\noindent\textbf{Step 4 -- Mass budget and DM fraction}
\begin{itemize}
    \item Using the best-fit parameters, evaluate the enclosed baryonic mass $M_\text{bar}(R_\text{max})$ [Eq.~\eqref{eq:mbar_gal}] and enclosed DM mass $M_\text{DM}(R_\text{max})$ [Eq.~\eqref{eq:massburkert}] at the outermost observed radius $R_\text{max}$.
    \item Compute the total mass $M_\text{tot} = M_\text{bar}(R_\text{max}) + M_\text{DM}(R_\text{max})$ [Eq.~\eqref{eq:mtot_dmfrac_gal}].
    \item Compute the DM mass fraction $\%M_\text{DM} = 100 \times M_\text{DM}(R_\text{max})/M_\text{tot}$.
\end{itemize}

\noindent\textbf{(optional) Step 5 -- Fit quality and $\chi^2_\text{red}$}
\begin{itemize}
    \item Assess the fit quality through the reduced chi-square $\chi^2_\text{red} = \chi^2 / (n - p)$ (Sec.~\ref{sec:validation}), where $n$ is the number of data points in the rotation curve.
    \item Compare the predicted curves [$v_\text{bar}(R)$, $v_\text{DM}(R)$, $v_\text{tot}(R)$] and the density profile $\rho_\text{Bur}(R)$ against the observations $v_\text{obs}(R_k) \pm \sigma_\text{err}(R_k)$—and, optionally, against the 5(6)-parameter benchmark derived from Eq.~\eqref{eq:chi2_3p_5p}~\cite{Li2020}.
    \item Examine the resulting $\%M_\text{DM}$ vs.\ $M_\text{tot}$ distribution across the sample (Figs.~\ref{fig:rotation_curves}--\ref{fig:DM_fraction}; SM Tab.~\ref{SM-tab:galaxy_params} and Fig.~\ref{SM-fig:galaxy_grid}).
\end{itemize}

\subsection{Galaxy clusters}

\noindent\textbf{Step 1 -- LoS velocities}
\begin{itemize}
    \item Load the galaxy cluster catalogs from the Coma (Tab.~\ref{tab:sdss_coma_dataset}) and SARS Abell (Tab.~\ref{tab:sars_abell_dataset}) datasets.
    \item For Coma, derive each galaxy's LoS velocity from its redshift via $v_{\text{LoS},k} \simeq c\,z_k$ [Eq.~\eqref{eq:vlos}].
    \item For SARS, use the tabulated $v_{\text{LoS},k}$ directly and compute $z_k = v_{\text{LoS},k}/c$.
\end{itemize}

\noindent\textbf{Step 2 -- Filtering}
\begin{itemize}
    \item Remove foreground and background interlopers in two stages (Sec.~\ref{sec:velocity_dispersion}): first retain only galaxies within a $\pm 6000\,\text{km s}^{-1}$ window around the peak of the velocity distribution.
    \item Then apply iterative MAD clipping—computing the median $\tilde{v}$, $\text{MAD} = \text{median}(|v_{\text{LoS},k} - \tilde{v}|)$, and $\sigma_\text{MAD} = \text{MAD}/0.6745$, and discarding entries with $|v_{\text{LoS},k} - \tilde{v}| > 3\sigma_\text{MAD}$—until convergence, obtaining the final sample of $N$ member galaxies.
\end{itemize}

\noindent\textbf{Step 3 -- Velocity dispersion and virial mass}
\begin{itemize}
    \item Compute the observed 1D LoS velocity dispersion $\sigma_\text{LoS}$ and the 3D mean squared velocity $\langle v^2 \rangle \simeq 3\,\sigma_\text{LoS}^2$ [Eq.~\eqref{eq:<v2>}] over the $N$ retained members.
    \item Solve Eqs.~\eqref{eq:M200} and~\eqref{eq:virial} simultaneously to obtain the virial radius $R_{200} = \sqrt{\frac{9\,\sigma_\text{LoS}^2}{800\pi\, G\, \rho_\text{crit}}}$ and virial mass $M_{200} = \frac{4\pi}{3}\,200\rho_\text{crit}\,R_{200}^3$.
    \item Restrict the sample to clusters satisfying $10^{13}\,M_\odot \le M_{200} \le 5 \times 10^{15}\,M_\odot$ to stay within the validity domain of the intracluster gas scaling relation (Sec.~\ref{sec:mass_computation}).
\end{itemize}

\noindent\textbf{Step 4 -- Baryonic and DM mass budget}
\begin{itemize}
    \item Compute the cluster bulk redshift $z_\text{cluster}$ as the median of the retained $z_k$, the luminosity distance $D_L \simeq c\,z_\text{cluster}/H_0$, and the distance modulus $\mu = 5\log_{10}\left[D_L/(10\,\text{pc})\right]$.
    \item Compute absolute magnitudes, intrinsic luminosities, and stellar masses via Eqs.~\eqref{eq:Mr_coma}--\eqref{eq:mass_coma} for Coma ($r$-band, $\mathcal{M}_{\odot,r} = 4.67$, $\Upsilon_r = 2.0$, including extinction $A_{r,k}$) and Eqs.~\eqref{eq:Mb_abell}--\eqref{eq:mass_abell} for SARS ($B$-band, $\mathcal{M}_{\odot,B} = 5.48$, $\Upsilon_B = 5.0$, extinction already corrected), and sum over all retained galaxies to obtain $M_\text{star} = \sum_{k=1}^N M_{\text{star},k}$.
    \item Estimate the intracluster gas mass $M_\text{gas}$ from $M_{200}$ via Eq.~\eqref{eq:mgas_def}~\cite{Giodini2009}.
    \item Compute the total baryonic mass $M_\text{bar} = M_\text{star} + M_\text{gas}$, the DM mass $M_\text{DM} = M_{200} - M_\text{bar}$ [Eq.~\eqref{eq:method_1}], and the corresponding mass fractions ($\%M_\text{DM} = 100 \times M_\text{DM}/M_{200}$, $\%M_\text{gas} = 100 \times M_\text{gas}/M_{200}$, and $\%M_\text{star} = 100 \times M_\text{star}/M_{200}$).
\end{itemize}

\noindent\textbf{(optional) Step 5 -- Velocity distribution and $\chi^2_\nu$}
\begin{itemize}
    \item Calculate the LoS velocity dispersions expected from baryons alone, $\sigma_\text{bar}$ [Eq.~\eqref{eq:sigma_bar}], and from the total mass, $\sigma_\text{sim}$ [Eq.~\eqref{eq:sigma_sim}].
    \item Shift the observed velocities to the cluster rest frame, $v = v_\text{LoS} - \langle v_\text{LoS} \rangle$, and divide them into a number of bins (e.g., 39) to obtain observed counts $O_k$.
    \item Overlay unit-normalized Gaussian distributions of widths $\sigma_\text{bar}$ and $\sigma_\text{sim}$ scaled by $N$ and the bin width (Fig.~\ref{fig:gauss}).
    \item For quantitative validation, evaluate the expected bin counts $E_k$ via Eq.~\eqref{eq:Ek_cluster}, iteratively merge adjacent low-count tail bins until $E_k \ge 1$ across all $b$ super-bins, and compute the reduced binned Pearson's chi-square $\chi^2_\nu$ with $p = 3$ [Eq.~\eqref{eq:chisq_cluster2}] (Figs.~\ref{fig:DM_vs_Mtot_cluster}--\ref{fig:cluster_comparison_literature}; SM Tab.~\ref{SM-tab:clusters_mass_budget2} and Fig.~\ref{SM-fig:cluster_grid2}).
\end{itemize}

\end{appendices}

\clearpage

\printbibliography

\clearpage
\singlespacing
\setcounter{section}{0}
\setcounter{figure}{0}
\setcounter{table}{0}
\setcounter{equation}{0}
\renewcommand{\thesection}{S\arabic{section}}
\renewcommand{\thefigure}{S\arabic{figure}}
\renewcommand{\thetable}{S\arabic{table}}
\renewcommand{\theequation}{S\arabic{equation}}
\renewcommand{\theHsection}{S\arabic{section}}
\renewcommand{\theHfigure}{S\arabic{figure}}
\renewcommand{\theHtable}{S\arabic{table}}
\renewcommand{\theHequation}{S\arabic{equation}}

\begin{center}
	{\Large\bfseries Supporting Material for:\\[0.3em]
		\textit{Dark Matter estimation as simple as possible}\par}
\end{center}
\vspace{1em}

\section{Galaxies}\label{sec:SM_galaxies}
This section reports the numerical results for the 47 SPARC spiral galaxies selected according to the criteria described in Sec.~2 of the main text. Table~\ref{SM-tab:galaxy_params} provides the best-fit parameters obtained with our 3(4)-parameter Differential Evolution (DE) method, the mass budget, and quality factor $\chi^2_{\text{red}}$. The overall comparison between observed and fitted rotation curves for every galaxy in the sample is presented in Fig.~\ref{SM-fig:galaxy_grid}.

{\small \setlength{\tabcolsep}{8pt}
	\begin{longtable}{l cccccc}
		\caption{For each galaxy named in the first column, we list the total mass $M_{\text{tot}}$, the DM fraction $\%M_{\text{DM}}$  enclosed within the outermost observed radius $R_{\text{max}}$, the Burkert central density $\rho_s$ and the core radius $r_s$, the disk and bulge stellar mass-to-light ratios $\Upsilon_{\text{disk}} / \Upsilon_{\text{bulge}}$, and the reduced chi-square $\chi^2_{\text{red}}$. An asterisk $^*$ marks galaxies without a bulge component in the SPARC dataset ($v_{\text{bulge}} = 0$).}\label{SM-tab:galaxy_params} \\
		\toprule
		\textbf{Galaxy} & \boldmath$M_{\text{tot}}$ [$M_\odot$] & \boldmath$\%M_{\text{DM}}$ & \boldmath$\rho_s$ [$M_\odot/\text{kpc}^3$] & \boldmath$r_s$ [kpc] & \boldmath$\Upsilon_{\text{disk}} / \Upsilon_{\text{bulge}}$ & \boldmath$\chi^2_{\text{red}}$ \\
		\midrule \endfirsthead
		\toprule
		\textbf{Galaxy} & \boldmath$M_{\text{tot}}$ [$M_\odot$] & \boldmath$\%M_{\text{DM}}$ & \boldmath$\rho_s$ [$M_\odot/\text{kpc}^3$] & \boldmath$r_s$ [kpc] & \boldmath$\Upsilon_{\text{disk}} / \Upsilon_{\text{bulge}}$ & \boldmath$\chi^2_{\text{red}}$ \\
		\midrule \endhead
		\bottomrule
		\endlastfoot
		
		ESO563-G021 & $9.6 \times 10^{11}$ & 87.8\% & $1.2 \times 10^{8}$ & 8.0 & 0.23$^*$ & 8.2 \\
		IC4202 & $3.4 \times 10^{11}$ & 80.6\% & $2.3 \times 10^{8}$ & 4.3 & 0.24 / 0.10 & 5.8 \\
		NGC0801 & $6.5 \times 10^{11}$ & 54.8\% & $1.8 \times 10^{6}$ & 38.7 & 0.66$^*$ & 5.7 \\
		NGC0891 & $1.8 \times 10^{11}$ & 73.0\% & $1.4 \times 10^{8}$ & 4.5 & 0.22 / 0.60 & 1.7 \\
		NGC1090 & $1.8 \times 10^{11}$ & 75.7\% & $7.7 \times 10^{7}$ & 4.9 & 0.30$^*$ & 1.3 \\
		NGC2403 & $7.8 \times 10^{10}$ & 79.7\% & $3.2 \times 10^{7}$ & 5.8 & 0.79$^*$ & 11.4 \\
		NGC2841 & $1.1 \times 10^{12}$ & 73.7\% & $9.2 \times 10^{6}$ & 23.1 & 1.27 / 0.98 & 1.7 \\
		NGC2903 & $1.7 \times 10^{11}$ & 79.4\% & $1.2 \times 10^{8}$ & 4.3 & 0.37$^*$ & 6.7 \\
		NGC2998 & $4.2 \times 10^{11}$ & 57.4\% & $5.1 \times 10^{6}$ & 21.1 & 0.84$^*$ & 2.9 \\
		NGC3198 & $2.1 \times 10^{11}$ & 76.1\% & $1.6 \times 10^{7}$ & 9.4 & 0.70$^*$ & 1.4 \\
		NGC3521 & $1.8 \times 10^{11}$ & 67.1\% & $1.8 \times 10^{7}$ & 14.2 & 0.58$^*$ & 0.2 \\
		NGC3893 & $1.3 \times 10^{11}$ & 72.2\% & $1.0 \times 10^{8}$ & 4.3 & 0.44$^*$ & 0.2 \\
		NGC3917 & $6.3 \times 10^{10}$ & 75.8\% & $5.4 \times 10^{7}$ & 4.7 & 0.44$^*$ & 1.1 \\
		NGC3953 & $1.7 \times 10^{11}$ & 47.4\% & $1.7 \times 10^{8}$ & 3.4 & 0.47$^*$ & 0.2 \\
		NGC3992 & $5.7 \times 10^{11}$ & 77.4\% & $1.0 \times 10^{8}$ & 6.4 & 0.44$^*$ & 0.7 \\
		NGC4088 & $1.5 \times 10^{11}$ & 56.8\% & $2.9 \times 10^{6}$ & 53.9 & 0.45$^*$ & 0.5 \\
		NGC4100 & $1.4 \times 10^{11}$ & 76.6\% & $1.7 \times 10^{8}$ & 3.4 & 0.42$^*$ & 0.5 \\
		NGC4157 & $2.4 \times 10^{11}$ & 70.1\% & $6.5 \times 10^{6}$ & 19.8 & 0.53 / 0.64 & 0.4 \\
		NGC4183 & $5.2 \times 10^{10}$ & 77.0\% & $6.7 \times 10^{7}$ & 3.4 & 0.47$^*$ & 0.4 \\
		NGC4217 & $1.3 \times 10^{11}$ & 77.0\% & $7.1 \times 10^{7}$ & 5.5 & 0.55 / 0.21 & 1.6 \\
		NGC4559 & $7.4 \times 10^{10}$ & 67.3\% & $1.5 \times 10^{7}$ & 7.7 & 0.54$^*$ & 0.2 \\
		NGC5005 & $1.8 \times 10^{11}$ & 41.8\% & $5.8 \times 10^{7}$ & 7.1 & 0.50 / 0.57 & 0.1 \\
		NGC5033 & $3.8 \times 10^{11}$ & 80.9\% & $6.9 \times 10^{7}$ & 6.5 & 0.45 / 0.51 & 2.2 \\
		NGC5055 & $3.7 \times 10^{11}$ & 76.5\% & $1.8 \times 10^{7}$ & 10.6 & 0.43$^*$ & 2.1 \\
		NGC5371 & $4.4 \times 10^{11}$ & 40.4\% & $4.3 \times 10^{5}$ & 7000.0 & 0.66$^*$ & 8.5 \\
		NGC5907 & $5.4 \times 10^{11}$ & 57.9\% & $1.8 \times 10^{6}$ & 44.0 & 0.98$^*$ & 5.3 \\
		NGC5985 & $6.0 \times 10^{11}$ & 84.7\% & $3.1 \times 10^{8}$ & 4.6 & 0.25 / 0.86 & 2.7 \\
		NGC6195 & $5.2 \times 10^{11}$ & 55.3\% & $6.3 \times 10^{6}$ & 23.5 & 0.39 / 0.76 & 1.6 \\
		NGC6503 & $6.7 \times 10^{10}$ & 83.7\% & $3.6 \times 10^{7}$ & 5.0 & 0.56$^*$ & 2.3 \\
		NGC6674 & $1.0 \times 10^{12}$ & 67.4\% & $1.1 \times 10^{6}$ & 74.8 & 1.41 / 0.77 & 1.3 \\
		NGC6946 & $1.2 \times 10^{11}$ & 61.3\% & $2.5 \times 10^{7}$ & 7.2 & 0.55 / 0.58 & 1.5 \\
		NGC7331 & $4.6 \times 10^{11}$ & 71.0\% & $1.4 \times 10^{7}$ & 15.6 & 0.42 / 0.57 & 1.3 \\
		NGC7814 & $1.9 \times 10^{11}$ & 75.3\% & $9.4 \times 10^{7}$ & 5.4 & 0.51 / 0.63 & 0.7 \\
		UGC00128 & $1.8 \times 10^{11}$ & 89.2\% & $1.9 \times 10^{7}$ & 8.1 & 0.33$^*$ & 8.3 \\
		UGC02487 & $1.8 \times 10^{12}$ & 79.5\% & $8.1 \times 10^{7}$ & 9.9 & 0.58 / 0.89 & 4.8 \\
		UGC03205 & $4.1 \times 10^{11}$ & 68.9\% & $6.1 \times 10^{6}$ & 21.8 & 0.89 / 1.19 & 3.7 \\
		UGC03546 & $2.2 \times 10^{11}$ & 74.4\% & $4.4 \times 10^{7}$ & 6.9 & 0.49 / 0.50 & 0.7 \\
		UGC04325 & $1.1 \times 10^{10}$ & 77.8\% & $3.1 \times 10^{8}$ & 1.4 & 0.50$^*$ & 0.5 \\
		UGC05721 & $9.2 \times 10^{9}$ & 86.7\% & $4.7 \times 10^{8}$ & 1.0 & 0.53$^*$ & 0.4 \\
		UGC06446 & $1.5 \times 10^{10}$ & 79.1\% & $1.2 \times 10^{8}$ & 2.0 & 0.51$^*$ & 0.5 \\
		UGC06614 & $6.6 \times 10^{11}$ & 80.7\% & $5.7 \times 10^{6}$ & 23.2 & 0.48 / 0.63 & 0.1 \\
		UGC06786 & $3.7 \times 10^{11}$ & 81.1\% & $3.6 \times 10^{7}$ & 9.5 & 0.81 / 0.90 & 2.2 \\
		UGC06983 & $4.1 \times 10^{10}$ & 78.6\% & $7.8 \times 10^{7}$ & 3.2 & 0.51$^*$ & 0.5 \\
		UGC08490 & $1.3 \times 10^{10}$ & 85.2\% & $1.8 \times 10^{8}$ & 1.6 & 0.74$^*$ & 0.5 \\
		UGC09133 & $1.2 \times 10^{12}$ & 74.2\% & $4.3 \times 10^{6}$ & 26.9 & 0.97 / 0.53 & 7.7 \\
		UGC11455 & $6.6 \times 10^{11}$ & 81.5\% & $7.9 \times 10^{7}$ & 8.0 & 0.24$^*$ & 1.7 \\
		UGC11914 & $2.1 \times 10^{11}$ & 47.2\% & $2.4 \times 10^{7}$ & 6997.5 & 0.61 / 1.02 & 0.5 \\
\end{longtable}}
\clearpage

\begin{figure}[H]
	\centering
	\includegraphics[width=\textwidth,height=0.86\textheight,keepaspectratio]{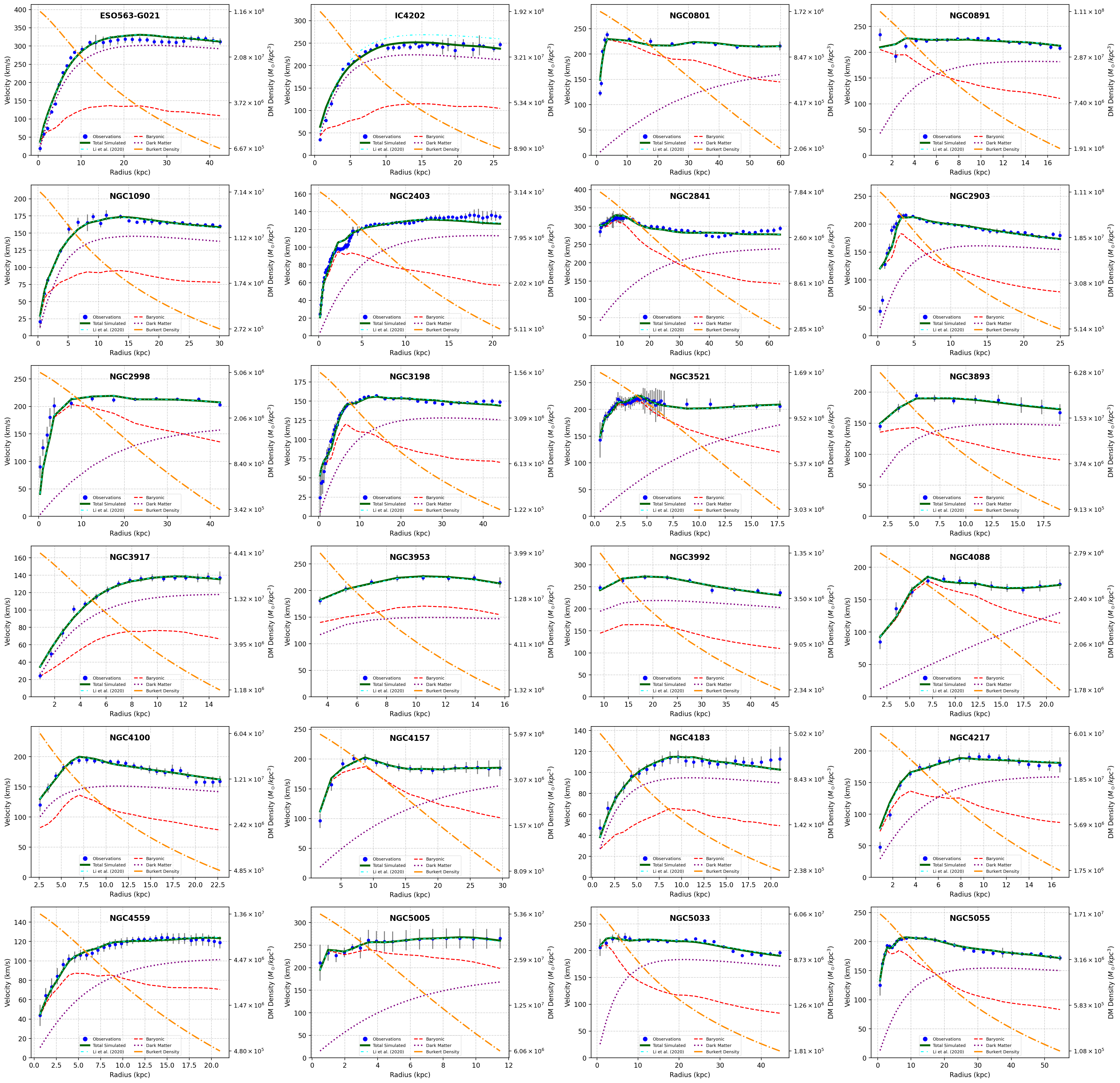}
	\caption{Rotation curves and Burkert DM density profiles for the analyzed SPARC galaxy sample. For each galaxy, the left vertical axis reports the kinematic velocities: experimental observations $v_\text{obs}$ with errors $\sigma_{\text{err}}$ (blue dots), the baryonic contribution $v_\text{bar}$ (red dashed line), DM velocity contribution $v_\text{DM}$ (purple dotted line), the total simulated rotational velocity $v_\text{tot}$ (green solid line) and the 5(6)-parameter MCMC benchmark of Li et al.~\cite{Li2020} (cyan dash-double-dotted line). The right vertical axis represents the Burkert DM density profile $\rho_\text{Bur}$ (orange dashed-dotted line). The parameters ($\rho_s, r_s, \Upsilon_\text{disk}, [\Upsilon_\text{bulge}]$) minimizing the $\mathcal{J}_{3p}$ cost function for each profile are reported in Tab.~\ref{SM-tab:galaxy_params}.}
	\label{SM-fig:galaxy_grid}
\end{figure}

\clearpage

\begin{figure}[H]
	\ContinuedFloat 
	\centering
	\includegraphics[width=\textwidth,height=0.86\textheight,keepaspectratio]{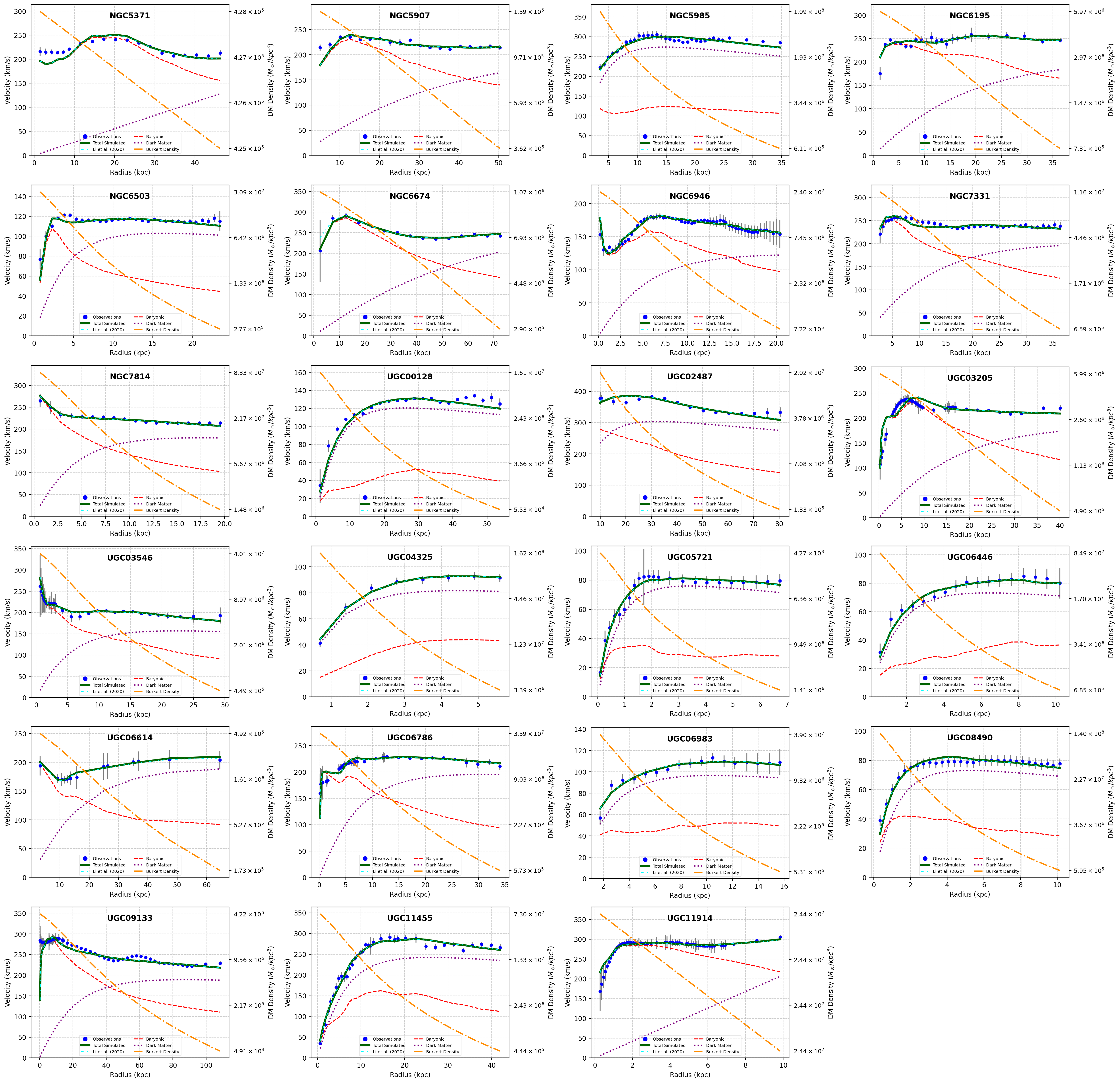}
	\caption[]{\textit{(Continued)}}
\end{figure}
\clearpage

\section{Clusters}\label{sec:SM_clusters}
\begin{figure}[H]
	\centering
	\includegraphics[width=\textwidth,height=0.80\textheight,keepaspectratio]{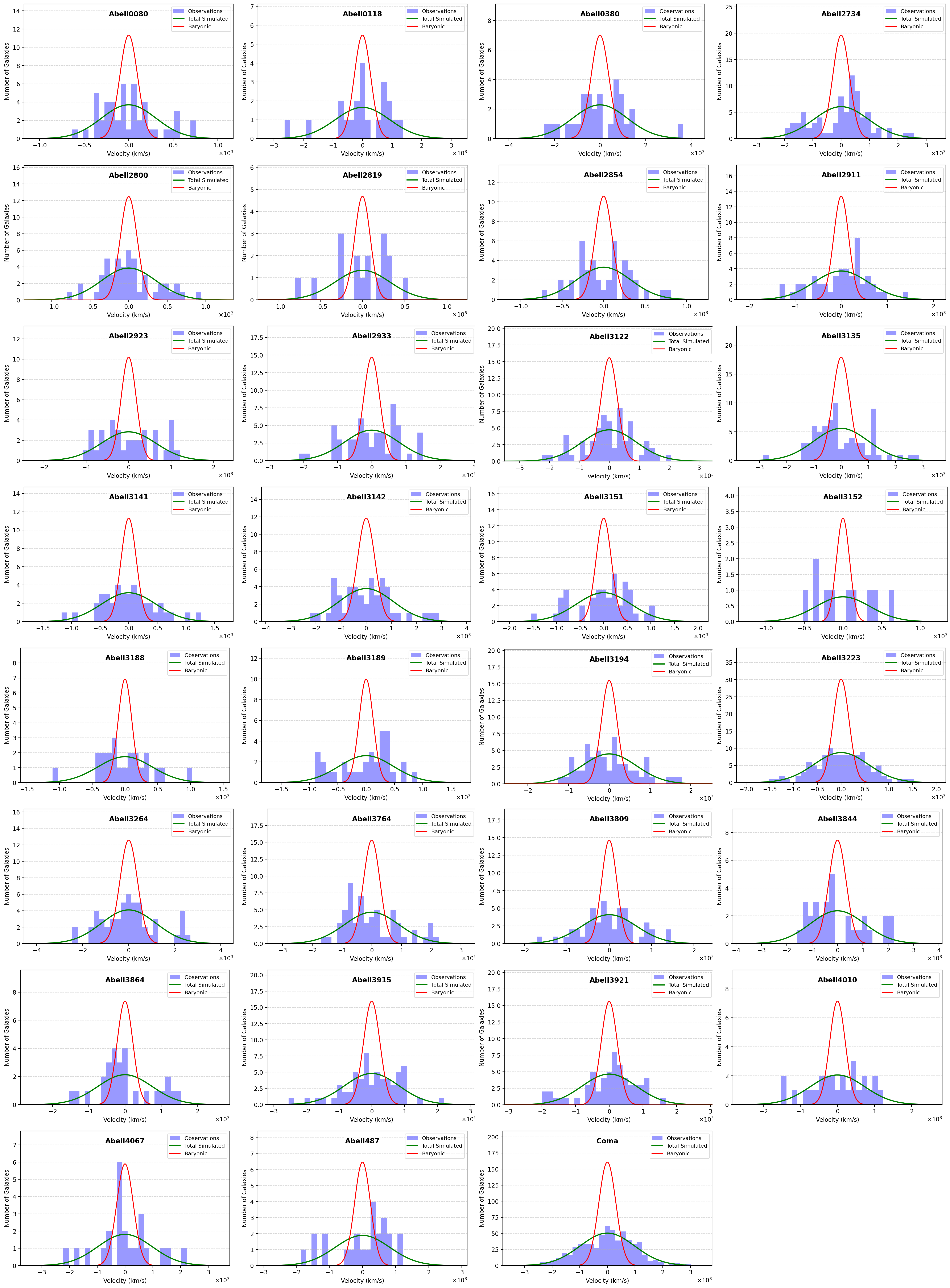}
	\caption{Velocity distribution for the full set of analyzed Abell and Coma galaxy clusters. The blue filled bars represent the observed galaxy counts $O_k$ binned by rest-frame line-of-sight velocity $v_{\text{LoS}} - \langle v_{\text{LoS}} \rangle$ ($\text{km s}^{-1}$). The red line illustrates the expected Gaussian distribution with width $\sigma_\text{bar}$ if the cluster's gravitational potential were sourced solely by the visible baryonic mass (stars and intracluster hot gas). The green line represents the Gaussian distribution with width $\sigma_\text{sim}$ predicted by the total mass, including the DM halo derived via the virial theorem.}
	\label{SM-fig:cluster_grid2}
\end{figure}

This section presents the numerical results for the 31 galaxy clusters analyzed in Sec.~3 of the main text, including the Coma cluster~\cite{KaggleComa} and 30 Abell clusters from the SARS catalog~\cite{Way2005}. Table~\ref{SM-tab:clusters_mass_budget2} lists the resulting mass budgets, goodness-of-fit metrics, and member counts sorted by increasing virial mass, while Fig.~\ref{SM-fig:cluster_grid2} displays the comparison between observed and simulated line-of-sight velocity distributions for every cluster in the sample.

\begin{table}[H]
	\centering
	\caption{For each cluster named in the first column, we report the total virial mass $M_{200}$, the DM fraction $\%M_{\text{DM}}$, the intracluster gas fraction $\%M_{\text{gas}} = M_{\text{gas}}/M_{200}$, the stellar mass fraction $\%M_{\text{star}} = M_{\text{star}}/M_{200}$, Pearson's reduced chi-square $\chi^2_{\nu}$, and $N$, reported as retained/initial member galaxies ($N$ out of the initial catalog entries) after the velocity filtering.}
	\label{SM-tab:clusters_mass_budget2}
	{\small \setlength{\tabcolsep}{8pt}
		\begin{tabular}{lcccccc}
			\toprule
			\textbf{Cluster} & \boldmath$M_{200}$ [$M_\odot$] & \boldmath$\%M_{\text{DM}}$ & \boldmath$\%M_{\text{gas}}$ & \boldmath$\%M_{\text{star}}$ & \boldmath$\chi^2_{\nu}$ & \boldmath$N$ \\
			\midrule
			Abell0080 & $4.70 \times 10^{13}$ & 89.34\% & 4.46\% & 6.20\% & 1.33 & 47/107 \\
			Abell2819 & $5.52 \times 10^{13}$ & 91.84\% & 4.61\% & 3.55\% & 1.38 & 17/47 \\
			Abell2854 & $5.86 \times 10^{13}$ & 90.22\% & 4.67\% & 5.11\% & 1.22 & 42/105 \\
			Abell3152 & $7.25 \times 10^{13}$ & 94.27\% & 4.88\% & 0.85\% & 0.38 & 10/53 \\
			Abell2800 & $7.29 \times 10^{13}$ & 90.45\% & 4.89\% & 4.66\% & 0.79 & 49/119 \\
			Abell3188 & $1.19 \times 10^{14}$ & 93.74\% & 5.41\% & 0.85\% & 0.59 & 22/46 \\
			Abell3141 & $1.77 \times 10^{14}$ & 92.24\% & 5.89\% & 1.87\% & 0.41 & 40/96 \\
			Abell3189 & $1.83 \times 10^{14}$ & 93.23\% & 5.93\% & 0.84\% & 1.39 & 33/85 \\
			Abell3223 & $3.10 \times 10^{14}$ & 91.59\% & 6.62\% & 1.79\% & 0.44 & 111/196 \\
			Abell3151 & $3.18 \times 10^{14}$ & 92.18\% & 6.66\% & 1.16\% & 1.56 & 46/101 \\
			Abell2911 & $3.40 \times 10^{14}$ & 92.36\% & 6.75\% & 0.89\% & 0.91 & 47/123 \\
			Abell2923 & $4.37 \times 10^{14}$ & 92.27\% & 7.12\% & 0.61\% & 1.46 & 36/110 \\
			Abell3809 & $4.39 \times 10^{14}$ & 92.19\% & 7.12\% & 0.69\% & 0.63 & 52/84 \\
			Abell3194 & $4.92 \times 10^{14}$ & 91.63\% & 7.30\% & 1.08\% & 1.05 & 57/94 \\
			Abell4010 & $6.55 \times 10^{14}$ & 91.80\% & 7.75\% & 0.45\% & 0.42 & 26/28 \\
			Abell3864 & $7.01 \times 10^{14}$ & 91.67\% & 7.86\% & 0.47\% & 1.26 & 27/88 \\
			Abell2933 & $8.32 \times 10^{14}$ & 91.33\% & 8.15\% & 0.52\% & 1.95 & 55/95 \\
			Abell3921 & $8.67 \times 10^{14}$ & 91.17\% & 8.22\% & 0.61\% & 1.36 & 59/82 \\
			Abell487  & $9.16 \times 10^{14}$ & 91.47\% & 8.31\% & 0.22\% & 1.02 & 24/85 \\
			Abell3915 & $9.43 \times 10^{14}$ & 90.95\% & 8.36\% & 0.69\% & 1.02 & 61/82 \\
			Abell3122 & $1.24 \times 10^{15}$ & 90.80\% & 8.86\% & 0.34\% & 1.31 & 60/87 \\
			Abell3764 & $1.27 \times 10^{15}$ & 90.80\% & 8.90\% & 0.30\% & 1.94 & 59/96 \\
			Abell0118 & $1.29 \times 10^{15}$ & 90.89\% & 8.93\% & 0.18\% & 1.17 & 21/36 \\
			Abell2734 & $1.46 \times 10^{15}$ & 90.47\% & 9.16\% & 0.37\% & 1.70 & 77/104 \\
			Abell4067 & $1.56 \times 10^{15}$ & 90.58\% & 9.30\% & 0.13\% & 1.42 & 23/49 \\
			Coma      & $1.57 \times 10^{15}$ & 90.15\% & 9.31\% & 0.55\% & 1.52 & 641/660 \\
			Abell3135 & $1.65 \times 10^{15}$ & 90.28\% & 9.41\% & 0.32\% & 1.86 & 71/109 \\
			Abell3844 & $2.04 \times 10^{15}$ & 89.95\% & 9.84\% & 0.21\% & 1.37 & 30/95 \\
			Abell3142 & $2.10 \times 10^{15}$ & 89.82\% & 9.90\% & 0.28\% & 0.96 & 48/110 \\
			Abell3264 & $2.73 \times 10^{15}$ & 89.40\% & 10.46\% & 0.14\% & 1.26 & 52/91 \\
			Abell0380 & $2.81 \times 10^{15}$ & 89.36\% & 10.52\% & 0.11\% & 0.78 & 29/99 \\
			\bottomrule
	\end{tabular}}
\end{table}

\end{document}